\documentclass[acmlarge]{acmart} 
\usepackage{balance}
\usepackage[commandnameprefix=always]{changes}
\usepackage{booktabs}
\usepackage{multirow}
\usepackage{xcolor}

\usepackage{float}
\usepackage{algorithm}
\usepackage{algpseudocode}
\usepackage{hyperref}
\usepackage{url}
\usepackage{algorithm}
\usepackage{graphicx}
\usepackage{subcaption}
\usepackage{algpseudocode}
\usepackage{amsmath}
\usepackage{geometry}

\usepackage{etoolbox}  
\usepackage{tikz}      
\usepackage{lipsum}
\usepackage{enumitem}
\usepackage{tabularx}
\usepackage{array}

\AtBeginDocument{%
  }

\setcopyright{acmlicensed}
\copyrightyear{2026}
\acmYear{2026}
\acmDOI{XXXXXXX.XXXXXXX}
\acmConference[Conference acronym 'XX]{}{June 03--05,
  2018}{Woodstock, NY}
\acmISBN{978-1-4503-XXXX-X/2018/06}

\begin{document}

\title{QualSense: From Detecting Social Interactions to Sensing Social Experience Quality with Smartwatch Audio}


\author{Md Sabbir Ahmed}
\authornote{Corresponding author.}
\orcid{0000-0001-8668-0120}
\affiliation{%
  \institution{University of Virginia}
  \department{Department of Systems and Information Engineering}
  \city{Charlottesville}
  \state{VA}
  \country{USA}
}
\email{msabbir@virginia.edu}

\author{Indrajeet Ghosh}
\affiliation{%
  \institution{University of Virginia}
  \department{Department of Systems and Information Engineering}
  \city{Charlottesville}
  \state{VA}
  \country{USA}
}
\email{vkw4ze@virginia.edu}

\author{Kaitlyn Dorothy Petz}
\orcid{0009-0007-9077-4905}
\affiliation{%
  \institution{University of Virginia}
  \department{Department of Psychology}
  \city{Charlottesville}
  \state{VA}
  \country{USA}
}
\email{kdp8y@virginia.edu}

\author{Alejandro Vistorte Salgado}
\affiliation{%
  \institution{University of Virginia}
  \department{Department of Systems and Information Engineering}
  \city{Charlottesville}
  \state{VA}
  \country{USA}
}
\email{jmr5jr@virginia.edu}

\author{Noah French}
\orcid{0000-0002-1124-7290}
\affiliation{%
  \institution{University of Virginia}
  \department{Department of Psychology}
  \city{Charlottesville}
  \state{VA}
  \country{USA}
}
\email{njf5cu@virginia.edu}

\author{Bethany A. Teachman}
\orcid{0000-0002-9031-9343}
\affiliation{%
  \institution{University of Virginia}
  \department{Department of Psychology}
  \city{Charlottesville}
  \state{VA}
  \country{USA}
}
\email{bteachman@virginia.edu}

\author{Subigya Nepal}
\affiliation{%
  \institution{University of Virginia}
  \department{Department of Computer Science}
  \city{Charlottesville}
  \state{VA}
  \country{USA}
}
\email{sknepal@virginia.edu}

\author{Laura E. Barnes}
\orcid{0000-0001-8224-5164}
\affiliation{%
  \institution{University of Virginia}
  \department{Department of Systems and Information Engineering}
  \city{Charlottesville}
  \state{VA}
  \country{USA}
}
\email{lb3dp@virginia.edu}

\renewcommand{\shortauthors}{Ahmed et al.}



\begin{teaserfigure}
  \centering
  \includegraphics[width=\linewidth]{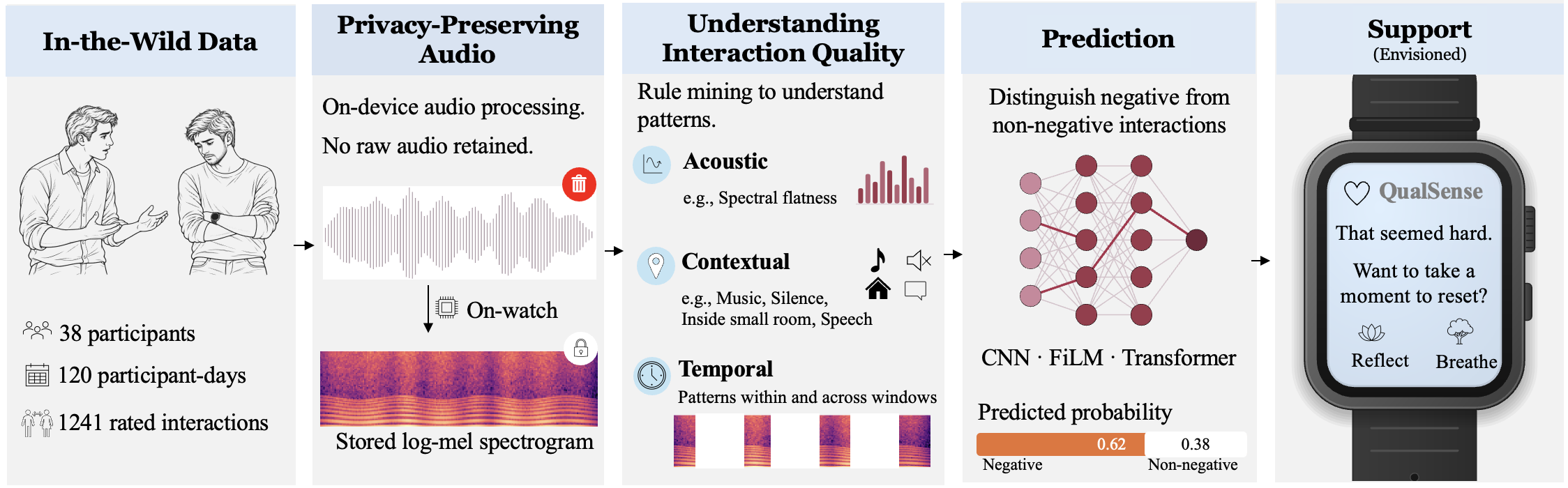}
  \Description{Teaser figure}
  \caption{QualSense moves social sensing beyond detecting whether or not an interaction occurs toward characterizing how it is subjectively experienced. Privacy-preserving acoustic representations derived on-device from smartwatch audio are used to characterize acoustic, contextual, and temporal patterns associated with participant-reported interaction quality, and used to distinguish negative from non-negative interaction experiences. Experience-aware sensing could ultimately enable timely support following difficult interactions. The support prompt on the right is an envisioned use, not a feature we built or tested; Section \ref{sec:designimplications} discusses what such a prompt should look like given the accuracy we observed.}
  \label{fig:teaser}
\end{teaserfigure}
\begin{abstract}
Audio models on phones and wearables can detect social interactions, but cannot discern their quality. Negative interactions can undermine wellbeing, lead people to avoid future interactions, and identify moments when support could help. We ask whether a smartwatch can sense negative interactions using the first in-the-wild dataset pairing smartwatch audio with self-report ratings from 38 participants across 120 combined days (total=1,241 interactions). Results indicate negative interactions are characterized by greater acoustic and contextual variability over time. Off-the-shelf sound and emotion models miss these characteristics, one even calling most negative windows happy. In contrast, our custom model uses acoustic and contextual features to distinguish negative experiences better than the baselines. These results establish the feasibility of sensing subjective social experience and open a path toward systems that could provide timely, lightweight support. We release data, models, and code to study not just when social interactions happen, but how people experience them.

\end{abstract}

\maketitle

\section{Introduction}

Social interactions are fundamental to everyday life and are closely intertwined with psychological and physical well-being. Importantly, not all interactions go well. Negative social experiences---including conflict, rejection, exclusion, and other unpleasant interpersonal encounters---can disproportionately shape well-being and subsequent social behavior \cite{Newsom_Rook_Nishishiba_Sorkin_Mahan_2005, Lincoln_2000, sakel2024social}. Repeated or salient negative experiences may contribute to withdrawal, avoidance, and negative interpretations of future social encounters, processes that are particularly relevant to conditions such as social anxiety \cite{hofmann2007cognitive, fung2017once}. Understanding when and how negative interactions occur in everyday life could therefore provide a foundation for future systems that offer timely support. Such systems might encourage reflection or adaptive emotion regulation following difficult interactions and, when clinically appropriate, support interventions targeting avoidance or negative post-event thinking \cite{flynn_post-event_2025, chen_interpretation_2020, liu2025regulation, michelle2026breaking}.

Ubiquitous computing research has made substantial progress toward sensing social behavior in everyday life. Numerous systems detect whether social interactions occur using wearable and mobile sensing \cite{SocialPulse_Demo_2025, SocialPulse_Detailed, SocialBit_Dhand_Dahima_etal_2026, Bari2018-os, wang2020social}. SocialBit, for example, examined social interaction detection in a clinical population \cite{SocialBit_Dhand_Dahima_etal_2026}, while Liang et al.\ studied interactions in semi-controlled environments within participants' homes \cite{Liang2023-gi}. More recently, SocialPulse demonstrated smartwatch-based interaction detection over extended real-world deployments \cite{SocialPulse_Demo_2025, SocialPulse_Detailed}. Collectively, this work establishes that wearable sensing can provide useful information about \emph{whether} social interaction is occurring. However, detecting the presence of an interaction is fundamentally different from understanding \emph{how that interaction is experienced}. Existing interaction-detection systems generally do not examine whether the sensing patterns accompanying interactions differ according to participants' perceptions of interaction quality.

Adjacent research has attempted to infer stress, affect, and interpersonal behavior from conversations. Bari et al.\ \cite{Bari_Rahman_Saleheen_Parsons_Buder_Kumar_2020}, for example, developed methods for detecting stressful conversations using physiological signals from a chest-worn sensor. Stress, however, is not equivalent to a negative social experience. An interaction may be experienced as negative because of rejection, dismissiveness, disagreement, embarrassment, or discomfort without necessarily eliciting a strong physiological stress response. Conversely, a (eu)stressful experience could be perceived as positive (e.g., going on a date) \cite{kloidt2024establishing}. Moreover, approaches that rely on chest-worn respiratory sensing do not translate directly to commodity smartwatches, where devices such as Fitbit and Apple Watch primarily expose respiratory-rate measurements during sleep \cite{noauthor_fitbit, noauthor-undated-av-apple}. These differences motivate approaches that can characterize negative social experiences using sensing modalities available during everyday interactions on consumer smartwatches.

Research on affective and interpersonal computing provides another potential pathway. Acoustic and conversational signals have been used to recognize behaviors such as blame and positive or negative affect \cite{Black_Katsamanis_Lee_Lammert_Baucom_Christensen_Georgiou_Narayanan_2010}, predict satisfaction from conversational dynamics \cite{Chowdhury_Stepanov_Riccardi_2016}, and classify emotional states from speech \cite{Sharan_Ren_Schuller_2025}. Yet two distinctions are important for our problem. First, much of this work has relied on structured interactions, domain-specific conversations, induced emotional speech, or labels assigned by external annotators. Such labels characterize observable behavior or expressed affect but may not reflect how an interaction was experienced by the person participating in it. Second, \emph{the emotions an individual expresses during an interaction are not  equivalent to their perception of the quality of that interaction}. A person may express anger or sadness without evaluating the interaction itself as negative; conversely, an interaction involving rejection, discomfort, or subtle dismissiveness may be experienced negatively without containing speech that a conventional emotion-recognition system classifies as negative affect. Thus, even accurate recognition of acoustic context or expressed emotion does not necessarily provide a valid proxy for subjective interaction quality.

This distinction becomes particularly important for naturalistic social sensing. General-purpose audio models such as YAMNet \cite{YAMNet}, pretrained on the large-scale AudioSet corpus \cite{gemmeke2017audio}, can recognize acoustic events and contexts, while speech-emotion-recognition models (e.g.,~\cite{Sharan_Mascolo_Schuller_2024}) learn representations intended to distinguish affective states. What remains unclear is whether these representations also contain information about the \emph{subjective experience} of naturally occurring social interactions. Evaluating this question requires data that temporally align wearable sensing with participants' own reports of their interactions and perceived quality of those interactions. Participant reports are central to our target construct: interaction negativity is defined here not as an externally observable property of a conversation, but as the reporting participant's appraisal of that experience. The same encounter may therefore be experienced differently by different interlocutors.

In this work, we present \textit{QualSense}, an investigation of negative social interactions using smartwatch-derived acoustic sensing collected during fully naturalistic everyday life. Rather than assuming that acoustic context, expressed emotion, or physiological stress is equivalent to negative interaction experience, we directly examine their relationship to participant-reported interaction quality. We first characterize the acoustic, contextual, and temporal patterns associated with windows originating from negative versus non-negative interactions. We then evaluate whether representations from general-purpose audio classification \cite{YAMNet} and speech-emotion recognition \cite{Sharan_Mascolo_Schuller_2024} provide useful proxies for participant-reported negative interactions. Finally, motivated by the limitations of these general-purpose representations, we develop a context-aware temporal approach for distinguishing brief sensing windows originating from negative vs. non-negative interactions (Figure \ref{fig:teaser}).

Through this investigation, we seek to move social sensing beyond recognizing \emph{that} social interactions occur towards understanding patterns associated with \emph{how} interactions are experienced. We ask:

\begin{itemize}
\item \textbf{RQ1:} What acoustic, contextual, and temporal characteristics distinguish windows originating from participant-reported negative versus non-negative social interactions?
\item \textbf{RQ2:} Do existing sound-classification and speech-emotion models, built for other tasks, capture which interactions participants rated as negative?
\item \textbf{RQ3:} Can a context-aware temporal model distinguish brief smartwatch-sensed windows originating from negative versus non-negative social interactions in everyday life?
\end{itemize}

Through these research questions, we make the following contributions to HCI and ubiquitous computing:

\begin{itemize}

\item \textbf{An in-the-wild empirical characterization of participant-reported negative social interactions from acoustic signals.}
We analyze smartwatch-derived acoustic data from 1,241 naturally occurring social interactions reported by 38 participants across 120 participant-days. We characterize how negative and non-negative interaction experiences differ in their acoustic characteristics, contextual patterns, and temporal dynamics, extending prior smartwatch-based social sensing \cite{SocialPulse_Detailed, SocialPulse_Demo_2025, Liang2023-gi} beyond detecting whether social interactions occurred toward examining how they were experienced.

\item \textbf{Evidence that existing audio and emotion models do not capture the perceived quality of an interaction.} Anyone building a system like this would first try a model that already exists, such as a general-purpose sound classifier or a speech-emotion model, and treat its output as a stand-in for how the interaction went. We evaluate both. The sound classifier labeled nearly every window as speech whether or not the interaction was rated negative, and the emotion model most often labeled windows from negative interactions as happy. We are careful about the implications of this finding. Part of the gap is that these models were built for other tasks and trained on other kinds of audio data. But the practical lesson holds either way: what is audible, and what emotion a model detects, are not the same as how the person experienced the interaction.

\item \textbf{A model that senses negative interactions from smartwatch audio, and what it reveals about the signal.} We build a model that tracks how the audio changes within a 15-second window and the acoustic context around it. Under leave-one-participant-out evaluation, it separates windows within negative vs. non-negative interactions well above chance and better than either off-the-shelf model, though the effect is small. Both the temporal structure and the context help distinguish negative interactions.

\item \textbf{Design implications for systems that respond to difficult social moments.} Given the observed accuracy, predictions should not trigger support on their own. We discuss how future systems should use such predictions: when to remain silent, when to ask the wearer rather than infer their experience, and why systems should consider changes from a person's own baseline rather than rely on a fixed acoustic signature (Section~\ref{sec:designimplications}).

\item \textbf{An open resource for experience-aware social sensing.}
We release the labeled dataset, codebase, and trained models to support future research on sensing and understanding subjective social experiences in everyday life.\footnote{Dataset and models: https://zenodo.org/records/22654440} \footnote{Codes: https://zenodo.org/records/22687533} To our knowledge, this is the first open resource that pairs smartwatch-derived acoustic representations from everyday social interactions with the participants’ own ratings of those interactions. This resource provides a foundation for investigating how wearable sensing can move beyond detecting social interaction toward characterizing and modeling how interactions are experienced.
\end{itemize}

\section{Related Work}

\subsection{Detecting Social Interactions and Characterizing Interaction Patterns} 

A longstanding goal of ubiquitous computing has been to sense social interaction from behavioral and environmental signals. Early work established that physical co-presence alone is insufficient to infer active social engagement. The Sociometer combined line-of-sight infrared sensing with low-level acoustic features to identify face-to-face conversations and characterize their duration and participants' speaking activity~\cite{choudhury2002sociometer,choudhury2003sensing,choudhury2004characterizing}. Building on this human-centric sensing paradigm, sociometric badges integrated audio, proximity, and accelerometer signals to characterize speaking activity, movement intensity, recurring encounters, and social-network dynamics in everyday workplace environments~\cite{olguin2007sociometric,olguin2008sensible,onnela2014using}. Other approaches incorporated body-motion coordination and orientation to identify conversational groups~\cite{matic2012multi,hung2014detecting}, while active RFID and BLE enabled interpersonal contact networks to be measured  ~\cite{cattuto2010dynamics,girolami2020sensing}. Prior research has examined group formation and spatial behavior in virtual environments, socio-spatial interfaces for in-person engagement, and conversational AI support for intergroup cooperation~\cite{williamson2021proxemics,guo2023normally,claggett2025relational}.  Across this work, a recurring challenge is that individual sensing modalities provide incomplete evidence of social engagement: proximity does not necessarily imply interaction, and nearby speech does not establish that the wearer is participating. Consequently, approaches have combined acoustic activity, interpersonal distance, body orientation, and coordinated movement to distinguish passive co-presence from active engagement~\cite{okamoto2008finding,wyatt2011inferring}.

More recent work has moved social interaction sensing toward commodity wearable devices and less constrained settings. Smartwatch-based systems have demonstrated the feasibility of detecting face-to-face conversations in semi-naturalistic, naturalistic, and clinical environments~\cite{Liang2023-gi,SocialBit_Dhand_Dahima_etal_2026,SocialPulse_Detailed,SocialPulse_Demo_2025}. Importantly, these systems can rely on privacy-sensitive acoustic representations rather than retaining intelligible speech, making longer-term sensing of everyday interactions more feasible. SocialPulse, for example, demonstrated on-device detection of naturally occurring social interactions over extended deployments using acoustic smartwatch sensing~\cite{SocialPulse_Detailed,SocialPulse_Demo_2025}. Together, this literature shows substantial progress in determining \emph{when} social interactions occur and characterizing observable properties such as speaking activity, duration, proximity, movement, and recurring social patterns.

However, these observable interaction patterns do not necessarily indicate how an interaction is subjectively experienced. Two interactions may contain similar speech activity, proximity, and duration while differing substantially in whether a participant experiences them as positive, neutral, or negative. Existing social-interaction sensing has largely treated the interaction itself as the target event, leaving comparatively little understanding of whether wearable sensing can characterize variation in participants' subjective experiences within those detected interactions. QualSense builds on this progression by shifting the sensing target from \emph{interaction occurrence} toward \emph{interaction experience}: we examine whether smartwatch-derived acoustic and contextual patterns differ between naturally occurring interactions that participants themselves report as negative versus non-negative.

\subsection{Sensing Emotion and Affect in Social Interactions}

Beyond detecting whether an interaction occurs, prior work has examined whether acoustic and conversational signals can reveal affective states during social interactions. Vocal affect is associated with joint variation in fundamental frequency, intensity, articulation rate, pause structure, spectral distribution, and voice quality. High-arousal states, for example, are generally associated with higher pitch and intensity and faster speech, whereas lower-arousal states tend to exhibit lower pitch and intensity, slower speech, and longer pauses. However, no single acoustic descriptor reliably identifies an affective state~\cite{banse1996acoustic,scherer2003vocal,juslin2003communication,ververidis2006emotional,el2011survey}. Evidence from naturalistic mobile sensing further suggests that vocal acoustics may be more sensitive to momentary affect than to stable emotional traits, although observed predictive associations remain modest~\cite{carlier2022search}.

Affect within social interactions is also shaped by dynamics between interlocutors rather than by the vocal characteristics of either speaker alone. Prior work has examined prosodic and spectral entrainment, cross-speaker adaptation, and temporal variation across conversational turns, demonstrating associations with interpersonal behavior, positive and negative affect, and relationship outcomes that may not be captured by static speaker-level summaries~\cite{lee2011analysis,lee2014computing,nasir2016complexity,nasir2017predicting}. This interactional perspective has also been extended to technology-mediated settings. Multimodal audio, video, and gameplay traces have been used to predict dyadic affiliation during cooperative online games~\cite{frommel2020recognizing}, while response latency, speaking duration, gaze, and nodding have been associated with perceived social experience during dyadic virtual-reality conversations~\cite{kim2025quantifying}. These studies demonstrate that temporal and interpersonal dynamics provide information about affective and social processes beyond isolated acoustic features.

More recent work has made it possible to study affect during everyday social interactions. Boateng et al.~\cite{boateng2026you} collected multimodal data from 13 couples managing type 2 diabetes and combined acoustic, linguistic, heart-rate, and inertial features to recognize self-reported arousal and valence, achieving balanced accuracies of 63.8\% and 78.1\%, respectively. However, the prediction target remains an individual's \emph{affective state} rather than the participant's \emph{evaluation of the interaction itself}. In contrast, QualSense targets participants' evaluations of their interactions by testing whether smartwatch-derived representations distinguish self-reported negative from non-negative interactions and whether representations learned for speech-emotion recognition transfer to this interaction-level outcome.

\section{Methods}

\subsection{Dataset}
\label{dataset_sec}

We use data from the SocialPulse study~\cite{SocialPulse_Detailed}, an IRB-approved deployment of a smartwatch-based system for detecting social interactions in everyday life~\cite{SocialPulse_Detailed,SocialPulse_Demo_2025}. The study included 38 participants recruited at a University, primarily from the student population. Of the participants, 34.21\% reported a first language other than English (e.g., Bengali or Chinese); 44.74\% identified as Asian and 10.53\% as multiracial (detailed demographics are in Table 1 of Supplementary). The data we release (Section~\ref{sec:datarelease}) are de-identified and derived, and their release is covered by the study's IRB approval.

SocialPulse uses multimodal sensing available on commodity smartwatches to detect social interactions in everyday life~\cite{SocialPulse_Detailed,SocialPulse_Demo_2025}. The system samples audio at 16~kHz in approximately 15-second sensing windows every 1.5 minutes. To accommodate timing variability and ensure 15 seconds of usable data, the system was configured to collect 16 seconds during each sensing period. Throughout this paper, we refer to these samples as 15-second windows, reflecting the intended sensing duration.

Audio was processed on-device in real time and converted to log-mel spectrograms using the preprocessing parameters used by YAMNet~\cite{YAMNet}: a 25-ms analysis window, 10-ms hop, 64 mel-frequency bands, and logarithmic compression. Raw audio was retained only transiently during this processing and subsequently deleted; only the derived log-mel representations were stored. Thus, the dataset used in QualSense does not contain recordings of participants' conversations or provide access to their linguistic content. Our analyses examine whether patterns in these sampled acoustic representations and their inferred contexts are associated with how participants experienced their interactions.

\begin{figure*}[!htbp]
    \centering
    \includegraphics[width=0.75\linewidth]{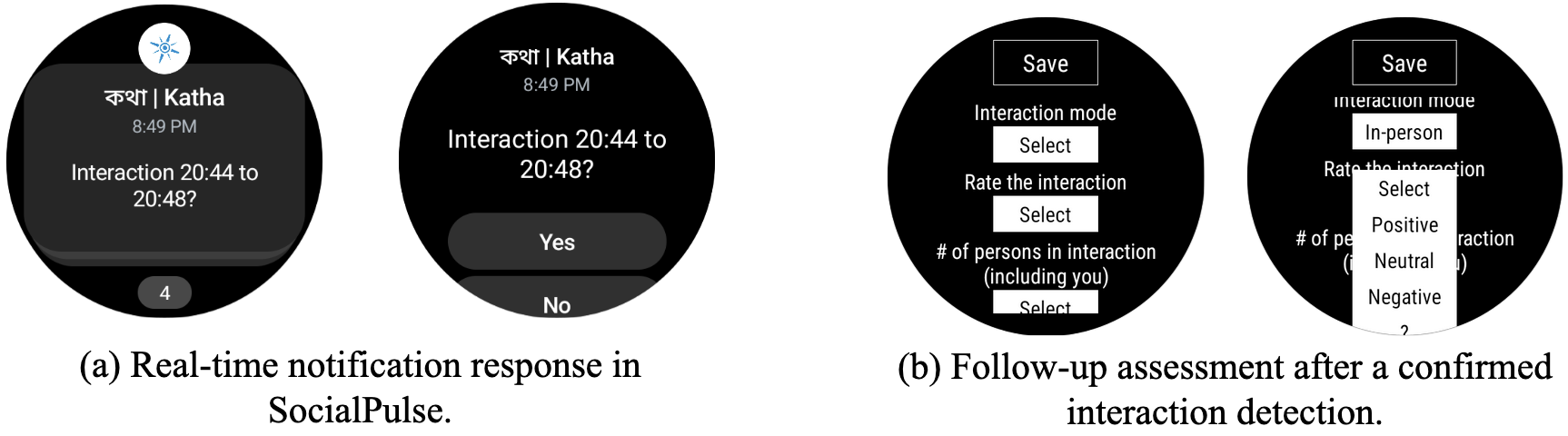}

    \caption{Screenshot of SocialPulse system \cite{SocialPulse_Detailed} showing how participants responded after automatic detection of social interactions and answered follow-up questions, including rating the interaction quality.}

    \label{fig:interact_annotate}
\end{figure*}

SocialPulse was deployed on Samsung Galaxy Watches and collected data from 38 participants across 120 participant-days, corresponding to an average of 3.16 days per participant ($SD=0.64$) and more than 900 hours of sensing data. Social interactions entered the dataset through three pathways. First, when SocialPulse automatically detected a potential interaction, the system prompted the participant to confirm whether an interaction had occurred. Second, participants could manually report an interaction and specify its start and end times. Third, approximately every 80--90 minutes, SocialPulse prompted participants to report interactions the system may have missed, including their start and end times. Regardless of how an interaction was identified, participants subsequently reported its interaction quality as \textit{positive}, \textit{negative}, \textit{neutral}, or \textit{uncertain} (Figure~\ref{fig:interact_annotate}), along with additional contextual information including interaction mode and number of people. These participant-provided ratings form the interaction-experience labels examined in this study.

Before constructing the analytic dataset, we resolved temporally overlapping interaction records within each participant. Overlaps could arise from nested interactions or from multiple records created through automatic detection, manual reporting, or subsequent editing. We grouped all temporally connected overlapping records into blocks and compared their participant-reported interaction quality, interaction mode (e.g., in-person or virtual), and number of people. When all records within a block contained identical responses across these fields, we treated them as referring to the same interaction and merged them into a single record spanning the earliest reported start time to the latest reported end time. When any of these responses differed, we excluded the entire overlapping block because the sensing interval could not be unambiguously associated with a single set of participant-reported interaction characteristics.

\subsection{Characterizing Negative and Non-Negative Interactions (RQ1)}
\label{acoustic_char_method}

\subsubsection{Acoustic Feature Extraction and Validation}

We formulated interaction quality as a window-level binary classification problem: negative versus non-negative. Participants labeled each interaction as negative, neutral, or positive, and each acoustic window sampled during an interaction inherited the participant-reported label for that interaction. For example, if a participant reported a negative interaction occurring from 8:45~AM to 9:15~AM, each acoustic window sampled by SocialPulse during that interval was assigned the negative label. We assigned negative interactions to class 1 and combined neutral and positive interactions into a non-negative class (class 0), because our target construct was the presence versus absence of participant-reported interaction negativity rather than general interaction valence. A participant rated the whole interaction once, but the model sees it as a series of 15-second windows, and every window inherits that one rating. A participant may label an entire interaction as negative because of a single bad exchange in the middle of an otherwise ordinary conversation. If this were to happen, all windows are labeled negative even though they can sound like any other conversation. The model may therefore be asked to find a difference that is  not there in the audio it is given, which may make the task harder than the label counts suggest. We return to this when interpreting the results in Section~\ref{sec:results}.

The retained log-mel representations most commonly contained 1,584 temporal frames and 64 mel-frequency bins. To maintain a consistent input duration across analyses, we retained only windows containing at least 1,584 frames (which corresponds to approximately 15.84 seconds of audio). Windows containing fewer than 1,584 frames were excluded, representing 0.45\% of all windows.

Because raw audio was unavailable, we derived mel-domain proxies for acoustic characteristics from the stored log-mel spectrograms. We first reversed the logarithmic compression to recover the mel-domain representation. However, this inversion does not reconstruct the original waveform or short-time fourier transform~(STFT); consequently, the derived features are not mathematically equivalent to those computed from the original STFT power spectrum.

Using the recovered mel-domain representation, we calculated frame-level spectral flatness, onset strength, and a decibel-energy proxy using \texttt{librosa}~\cite{mcfee2015librosa}. The \textit{decibel-energy proxy} reflects relative acoustic energy, with higher values indicating greater acoustic intensity. \textit{Onset strength} captures changes in spectral energy over time, with higher values indicating greater acoustic change or event activity. \textit{Spectral flatness} characterizes how acoustic energy is distributed across the spectrum, higher values indicating a more noise-like spectrum and lower values indicating a more tone-like spectrum. For each sensing window, we computed the mean and standard deviation of each feature, to capture its typical level and within-window variability, respectively. 

To evaluate how closely the log-mel derived features corresponded to conventionally extracted acoustic features, we used an external audio dataset \cite{ESC_Piczak_2015} for which raw waveforms were available and, for each recording, extracted the corresponding acoustic features directly from the waveform. We then generated the same log-mel representation used by SocialPulse and independently calculated the mel-derived versions of these features. We quantified the correspondence between each waveform-derived feature and its mel-derived counterpart using Spearman correlation. The correlation coefficient for each of the features was over 0.80. This validation assesses how well the retained log-mel representations preserve the acoustic characteristics used in subsequent analyses. 

\subsubsection{Acoustic Context Selection and Prevalence}

In addition to the mel-derived acoustic features, we used YAMNet-predicted acoustic contexts as contextual behavioral markers. As part of the SocialPulse study, approximately every 80--90 minutes, participants were presented with the five most frequently predicted acoustic contexts and asked to rate each prediction as correct, incorrect, or maybe. We excluded "maybe" responses when calculating context-specific correctness because these responses represented participant uncertainty. Because context-validation prompts were administered periodically rather than synchronized with social interactions, context-specific correctness was estimated using all available study-wide annotations.

To reduce the inclusion of unreliable or sparsely occurring contexts in the association-rule analysis, we first retained contexts with participant-rated correctness greater than 50\%. Among the contexts meeting this criterion, we selected the four most frequently predicted during social interactions. For each sensing window, we then calculated the percentage of YAMNet predictions assigned to each selected context. These within-window prevalence measures were used as contextual behavioral markers in the association-rule analysis.

\subsubsection{Temporal Variation Across Interaction Windows}

We examined whether negative and non-negative interactions differed in the temporal variability of their acoustic and contextual characteristics. For each continuous behavioral marker, we calculated absolute difference between consecutive sensing windows within an interaction and averaged them across the interaction, producing an interaction-level measure of temporal variation for each marker. 

In addition to changes in individual behavioral markers, we examined variation in the sequence of YAMNet context predictions across consecutive sensing windows. We represented the predicted contexts, generated by YAMNet at 0.48-second intervals, within each window as an ordered sequence of categorical tokens and calculated the Levenshtein distance between the context sequences of consecutive windows. Levenshtein distance measures the minimum number of insertions, deletions, and substitutions required to transform one sequence into another; larger values therefore indicate greater change in the sequence of predicted acoustic contexts. We calculated distances for each pair of consecutive windows within an interaction and averaged these distances to obtain an interaction-level measure of contextual sequence variation.

For example, consider two sensing windows with predicted context sequences ${\text{Speech}, \text{Silence}, \text{Music}, \text{Inside small room}}$ and ${\text{Silence}, \text{Inside small room}, \text{Speech}, \text{Music}}$. Although the windows contain the same set of predicted contexts, their ordering differs, resulting in a non-zero Levenshtein distance. Identical sequences, in contrast, have a distance of zero.

Unlike the context-prevalence analysis, which was restricted to four frequent and participant-validated contexts, the sequence-variation analysis included all predicted YAMNet contexts. The objective was not to interpret individual context labels as accurate semantic descriptions of the environment, but to quantify changes in YAMNet's acoustic-context representation across consecutive windows. Thus changes in the sequence of predicted contexts could still indicate temporal variation in the acoustic environment, even when those contexts were not participant-validated.

\subsubsection{Association-Rule Mining.}

To identify combinations of acoustic and contextual behavioral markers associated with participant-reported interaction quality, we conducted association-rule mining. Following prior sensing-based rule-mining studies~\cite{xu2019leveraging,doryab2019identifying}, we discretized each continuous behavioral marker into three quantile-based categories: low, medium, and high. We characterized each resulting rule using support, confidence, and lift.

Let (A) denote the antecedent and (C) the consequent. For example, (A) could represent a combination such as low Speech prevalence and low mean acoustic energy, whereas (C) could indicate that the window originated from a participant-reported negative interaction.

Support represents the proportion of all windows containing both \(A\) and \(C\):

$$
\operatorname{Support}(A \rightarrow C)
=
\frac{\text{\# of windows containing both } A \text{ and } C}
{\text{\# of all windows}}.
$$

Confidence represents the proportion of windows containing \(C\) among those containing \(A\):

$$
\operatorname{Confidence}(A \rightarrow C)
=
\frac{\operatorname{Support}(A \rightarrow C)}
{\operatorname{Support}(A)}.
$$

Lift compares this confidence with the overall prevalence of \(C\):

$$
\operatorname{Lift}(A \rightarrow C)
=
\frac{\operatorname{Confidence}(A \rightarrow C)}
{\operatorname{Support}(C)}.
$$

A lift greater than 1 indicates that (C) occurs more frequently among windows containing (A) than would be expected from the overall prevalence of (C). A lift of 1 indicates no association, whereas a lift below 1 indicates that (C) occurs less frequently when (A) is present.

\subsubsection{Association-Rule Selection and Evaluation}

Following previous passive-sensing research that used association-rule mining to examine loneliness~\cite{doryab2019identifying}, we used a minimum global support of 0.10 as the reporting criterion for non-negative-interaction rules. However, the same criterion could not be applied to negative-interaction rules. Only 413 windows, representing 4.78\% of all eligible windows, belonged to negative interactions; consequently, the global support of a rule with a negative consequent could not exceed 4.78\%. We therefore applied class-specific criteria. For the window-level analysis, we evaluated minimum support counts of 100, 150, and 200 negative-interaction windows, corresponding to 24.21\%, 36.32\%, and 48.43\% of the 413 negative windows, respectively. Similarly, for the temporal-pattern analysis, we evaluated minimum counts of 10, 15, and 20 interactions among the 52 negative interactions containing at least two eligible windows, corresponding to 19.23\%, 28.85\%, and 38.46\% of those interactions.

Relatively low confidence can be expected for rules whose consequent is rare. Prior work has argued that confidence should be evaluated relative to the prevalence of the consequent~\cite{yan2009confidence}. Research in other domains has similarly shown that high-confidence rules can be difficult to identify for minority classes~\cite{Gu_Lifang_2003_william_simon_rule_dis,Harpaz_Chase_Friedman_2010}. For example, Li et al.~\cite{Li_Zhang_Kang_Xin_Shi_2017} interpreted a rule with 7.22\% confidence relative to an outcome prevalence of 1.65\%, representing a confidence 4.37 times the baseline prevalence.

Accordingly, we did not use a common substantive minimum-confidence requirement for the two interaction classes. Instead, we interpreted confidence relative to the window-level prevalence of the consequent. For example, if a negative-interaction rule has a confidence of 0.09, then 9\% of its antecedent-matching windows are negative, compared with 4.78\% of all eligible windows. This corresponds to a lift of approximately

$$
\frac{0.09}{0.0478} = 1.88,
$$

representing a 4.22-percentage-point absolute increase over baseline.

The same logic runs the other way for non-negative rules. Because 95.22\% of windows are non-negative, a rule needs a confidence above that figure before its lift rises above 1, so even confidence of 0.96 is barely above chance for that class.

Therefore, neither low nor high confidence should be interpreted without reference to the baseline prevalence of the consequent. We considered support, confidence, and lift jointly when interpreting the resulting rules, with lift providing a prevalence-adjusted measure of whether a pattern was positively associated with a given interaction class.
 
\subsection{Existing Audio and Emotion Models as Proxies for Interaction Quality (RQ2)}

\subsubsection{General-Purpose Audio Model}

Whereas RQ1 used YAMNet predictions as contextual behavioral markers, here we evaluated whether the model's class predictions could themselves serve as a proxy for participant-reported interaction quality. YAMNet produces scores for 521 AudioSet classes every 0.48 seconds. For each interaction window, we averaged the score for each class across all time steps within the window and assigned the class with the highest mean score as the window-level predicted class. We then compared the distribution of these predicted classes between negative- and non-negative-interaction windows.

\subsubsection{Speech Emotion Recognition Model}

We implemented the YAMNet-based speech emotion recognition model of Sharan et al.~\cite{Sharan_Mascolo_Schuller_2024}, which was compatible with the log-mel spectrograms available in QualSense. Because the original implementation was unavailable, we reproduced the architecture from the published description and evaluated it using 24-fold leave-one-participant-out cross-validation on RAVDESS \cite{Livingstone_Russo_2018}. Where implementation details were unspecified, we followed standard practices. For example, we trained the full network for 50 epochs and retained the weights with the lowest validation loss.

Our reproduction achieved 67.45\% macro-average sensitivity, compared with 71.1\% reported by Sharan et al. Class-specific sensitivity was 87.50\%, 71.35\%, 69.27\%, and 41.67\% for Angry, Happy, Sad, and Neutral, respectively, compared with 85.4\%, 72.9\%, 72.9\%, and 53.1\% in the original study. Thus, performance was similar for Angry, Happy, and Sad, with the largest discrepancy for Neutral, which was also the weakest-performing class in the original study. 

We then applied the best-performing fold-specific model to QualSense. Because RAVDESS recordings averaged \(3.70 \pm 0.34\) seconds \cite{Sharan_Mascolo_Schuller_2024} whereas QualSense windows contained 15 seconds of audio, we divided each QualSense window into four sub-windows, obtained emotion probabilities for each, and averaged these probabilities across sub-windows. Each window was assigned the emotion class---Angry, Happy, Sad, or Neutral---with the highest mean probability.

\subsection{QualSense: Detecting Negative Interaction Experiences (RQ3)}
\label{sec:rq3}
QualSense integrates three complementary sources of acoustic information: log-mel representations encoding the sensed acoustic signal, YAMNet-predicted contexts describing the broader acoustic environment, and YAMNet embeddings providing learned general-purpose acoustic representations. To capture temporal structure within each window, we divided its log-mel representation into \(n\) contiguous sub-windows. The model first learned an acoustic representation for each sub-window and then modeled relationships across these representations to classify the complete window as belonging to a negative or non-negative interaction.

For each value of \(n\), we used the largest number of leading frames, up to 1,584, that was divisible by \(n\), allowing each window to be divided into equal-length sub-windows. For example, when \(n=10\), the first 1,580 frames were divided into ten \(158\times64\) sub-windows; when \(n=11\), all 1,584 frames were divided into eleven \(144\times64\) sub-windows. Importantly, the 1,584-frame eligibility criterion was applied before this configuration-specific truncation, ensuring that the same set of windows was evaluated across all values of \(n\).

We selected \(n=11\) as the initial configuration based on the temporal resolution of the corresponding YAMNet representations. Each window typically contained approximately 33 YAMNet outputs, generated at 0.48-second intervals; dividing the window into 11 sub-windows therefore corresponded to approximately three YAMNet outputs per sub-window while preserving multiple temporal positions for subsequent modeling. We treated \(n=11\) as a design heuristic rather than an assumed optimum and subsequently evaluated \(n=1,\ldots,11\) in a sensitivity analysis to determine how temporal segmentation granularity affected classification performance.

\subsubsection{Encoding Acoustic Information from Log-Mel Spectrograms}

Within each LOPOCV fold, the log-mel values were standardized using the mean and standard deviation estimated only from the training participants. These training-derived statistics were then applied to the validation and test data. Each standardized log-mel representation was divided into \(n\) contiguous temporal sub-windows, as described above. A singleton channel dimension was added so that each sub-window could be treated as a two-dimensional time--frequency input to a convolutional encoder. The same CNN encoder, with shared weights, was applied independently to each sub-window.

The encoder comprised three \(3\times3\) convolutional layers with same padding and 4, 8, and 8 filters, respectively. Each convolutional layer used a ReLU activation followed by batch normalization. We intentionally kept the number of filters small to limit model capacity and parameter count. Following the convolutional layers, global average pooling summarized each feature map, and a 16-unit fully connected layer produced a 16-dimensional acoustic representation, \(\mathbf{a}_i\), for sub-window \(i\). Applying the shared encoder across all \(n\) sub-windows therefore produced an ordered sequence of acoustic representations, ($\mathbf{A} = (\mathbf{a}_1, \mathbf{a}_2, \ldots, \mathbf{a}_n)$), while preserving their temporal order.

\subsubsection{Context-Aware Modulation of Acoustic Representations}

To condition the CNN-derived acoustic representations on their broader acoustic context, we used two complementary outputs from YAMNet \cite{YAMNet}: predicted acoustic-context labels and 1,024-dimensional embeddings. The context labels correspond to YAMNet's predicted AudioSet classes, whereas the embeddings are intermediate acoustic representations produced before YAMNet's final classification layer.

We temporally aligned the YAMNet outputs with the \(n\) log-mel sub-windows using their output timestamps, spaced at 0.48-second intervals. Within each LOPOCV fold, we identified the 10 most frequently predicted acoustic contexts using only the training participants and mapped all remaining contexts to an \textit{Other} category. For each sub-window, we constructed an 11-dimensional context-proportion vector corresponding to the 10 selected contexts and the \textit{Other} category. Each element represented the proportion of YAMNet-predicted labels assigned to that sub-window that belonged to the corresponding category. The context vocabulary and its ordering were determined exclusively from the training data and subsequently fixed for the validation and test data within that fold to prevent information leakage.

For each sub-window, we also averaged the 1,024-dimensional YAMNet embeddings assigned to that sub-window. These mean embeddings were standardized independently from the log-mel representations using statistics estimated only from the training participants. A 16-unit ReLU fully connected layer then projected each standardized mean embedding into a 16-dimensional representation.

The projected 16-dimensional embedding was concatenated with the corresponding 11-dimensional context-proportion vector, producing a 27-dimensional conditioning representation for each sub-window. This representation was passed through a 16-unit ReLU fully connected layer and subsequently used to generate sub-window-specific scaling and shifting parameters, \(\boldsymbol{\gamma}_i\) and \(\boldsymbol{\beta}_i\). These parameters conditioned the corresponding CNN-derived acoustic representation, \(\mathbf{a}_i\), using feature-wise linear modulation (FiLM) \cite{film_paper18_Perez_AAAI}:
\[
\tilde{\mathbf{a}}_i =
\left(1+\boldsymbol{\gamma}_i\right)\odot\mathbf{a}_i
+\boldsymbol{\beta}_i,
\]
where \(i\) denotes the temporal sub-window, \(\odot\) denotes element-wise multiplication, and \(\tilde{\mathbf{a}}_i\) represents the resulting context-aware acoustic representation.

Only YAMNet-predicted contexts were provided to the predictive model; participants' manual evaluations of these predictions were not used. This design allowed interaction quality to be identified without requiring user-provided contextual information. We therefore retained all YAMNet predictions, including predictions that participants had evaluated as incorrect. Although an incorrect predicted class may not accurately describe the underlying acoustic context, different predictions reflect different responses of YAMNet to the acoustic input and consequently provide distinct conditioning signals. The model could therefore learn whether these signals were informative for modulating the acoustic representations rather than relying on manually validated context labels.

\subsubsection{Temporal Modeling and Classification Head}

Because the shared CNN encoder processed each sub-window independently, we added a learned 16-dimensional positional embedding to each context-aware acoustic representation, \(\tilde{\mathbf{a}}_i\), allowing the temporal model to distinguish the relative positions of the sub-windows within the complete audio window.

The resulting sequence of position-aware acoustic representations was passed through a Transformer block. Its self-attention mechanism modeled relationships among representations from different temporal sub-windows, allowing information from each sub-window to be interpreted in relation to the rest of the audio window. Global average pooling was then applied across the \(n\) Transformer outputs to produce a single 16-dimensional representation of the complete window.

This window-level representation was passed through a 16-unit ReLU fully connected layer followed by dropout with a rate of 0.1. Finally, a single-unit sigmoid output layer produced the predicted probability that the complete audio window belonged to the negative-interaction class.

\begin{figure}
    \centering
    \includegraphics[width=1\linewidth]{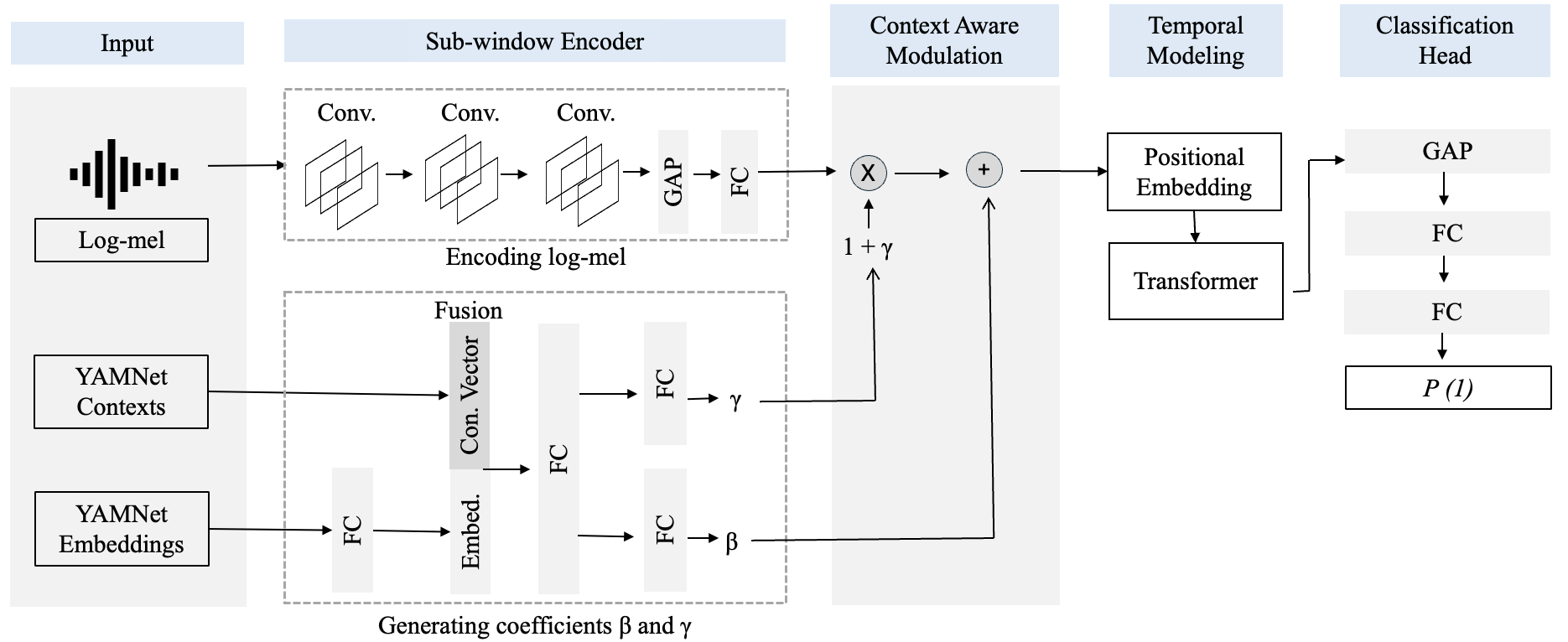}
    \caption{Overview of the architecture of the model to predict interaction quality. Conv.: Convolution layer, Embed.: Embeddings, FC: Fully Connected layer, GAP: Global Average Pooling layer, \(P(1)\): probability to belong class 1 (i.e., negative interaction)}
    \label{fig:model_arch}
\end{figure}

\subsubsection{Training, Validation, and Testing}

We evaluated the model using 38-fold leave-one-participant-out cross-validation (LOPOCV), with one participant held out for testing in each fold. After excluding windows with fewer than 1,584 log-mel frames, we enumerated all two-participant validation sets among the remaining 37 participants. For each candidate pair, we compared the prevalence of negative eligible windows with that among the remaining 35 training participants. We retained pairs whose negative-window prevalence differed from the training prevalence by no more than 5\% of the training prevalence and, among these, selected the pair containing the largest number of negative windows. The remaining 35 participants formed the training set.

Within each fold, we initialized the bias of the final sigmoid unit using only eligible windows from the training participants:
\[
b_0 = \log\left(\frac{N_1}{N_0}\right),
\]
where \(N_1\) and \(N_0\) denote the numbers of negative- and non-negative-interaction training windows, respectively. This initialization makes the initial bias-only prediction equal to the fold-specific prevalence of negative windows rather than the 0.5 probability implied by a zero bias, providing a prevalence-informed starting intercept.

To address class imbalance, we trained the model using class-weighted binary focal loss, with inverse-frequency class weights computed from the training data within each fold. Before focal modulation, these weights assign equal aggregate nominal weight to the two classes, while the focal factor reduces the contribution of well-classified examples. We optimized the model using AdamW with a decoupled weight-decay coefficient of \(10^{-4}\).

We evaluated batch sizes of 64, 128, and 192 and learning rates of \(10^{-2}\), \(10^{-3}\), and \(10^{-4}\) through grid search. The inclusion of relatively large batch sizes increased the expected representation of the minority class within individual batches. Based on LOPOCV performance in the sensitivity analysis, a batch size of 128 and learning rate of \(10^{-4}\) were selected and used for the primary analyses reported throughout the paper. Performance across all batch-size and learning-rate combinations is reported in Table 2 of the Supplementary Material.

Each fold-specific model was trained for a maximum of 50 epochs. Early stopping monitored validation loss with a patience of 10 epochs, and model weights from the epoch with the minimum validation loss were restored. Using the restored model, we then selected a fold-specific decision threshold that maximized negative-class F1 across the pooled windows from the two validation participants. Within each fixed hyperparameter configuration, the held-out test participant did not contribute to training-derived preprocessing, model fitting, early stopping, or decision-threshold selection.

For evaluation, each test-window probability was converted to a class label using the decision threshold selected from the corresponding validation data. Sensitivity and specificity were defined as recall for the negative and non-negative classes, respectively, and balanced accuracy was computed as their arithmetic mean. Precision and F1 were computed as class-support-weighted averages across both classes. We used balanced accuracy as the primary performance metric because it weights sensitivity and specificity equally and is therefore appropriate for evaluating performance under class imbalance.

\subsubsection{Comparison with Emotion-Based Baseline}
\label{sec:emotion_baseline}

To evaluate whether emotion-model outputs could support direct prediction of interaction quality, we trained a logistic regression classifier using the four emotion probabilities (Angry, Happy, Sad, and Neutral) output by the reproduced speech-emotion model as features. The classifier was trained to distinguish negative from non-negative interaction windows and evaluated on the same 8,636 windows using the same LOPOCV protocol as QualSense. Within each fold, we used the same validation-participant selection and threshold-selection procedures as QualSense and applied balanced class weights to account for class imbalance.

\section{Results}
\label{sec:results}
\subsection{RQ1: Characterizing Negative and Non-Negative Interactions}
\label{characterize_int}

\subsubsection{Descriptive Characteristics}
\label{descriptive_char}

\begin{figure}
    \centering
    \includegraphics[width=1\linewidth]{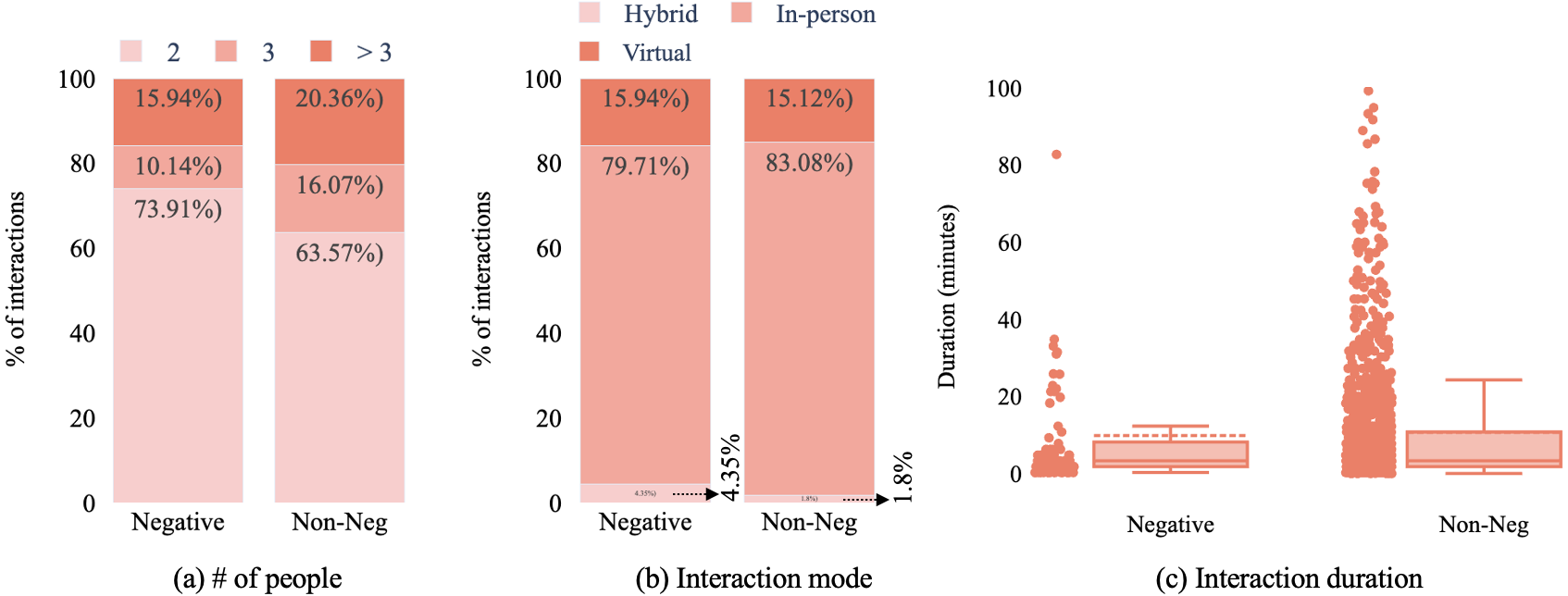}
    \caption{Descriptive characteristics of negative and non-negative interactions by (a) number of people involved, (b) interaction mode, and (c) interaction duration. In (c), points represent individual interactions. For readability, 12 interactions lasting more than 100 minutes are not displayed; however, all interactions were included in the box-plot statistics.}
    \label{fig:descriptive_diff}
\end{figure}

After preprocessing, 1,241 interactions remained, comprising 11.3 hours of negative interactions and 208.15 hours of non-negative interactions. Of the 38 participants, 19 reported at least one negative interaction during the three-day study period. Negative interactions were more often dyadic than non-negative interactions (73.91\% vs. 63.57\%), whereas interactions involving more than three people were more common among non-negative interactions (20.36\% vs. 15.94\%) (Figure~\ref{fig:descriptive_diff}). Most interactions in both groups occurred in person, although this proportion was slightly lower for negative than non-negative interactions (79.71\% vs. 83.08\%). Hybrid interactions were more common among negative interactions (4.35\% vs. 1.80\%), while virtual interactions occurred at similar proportions (15.94\% vs. 15.12\%). Negative interactions also tended to be shorter: the third quartile ($Q_3$) was 8.15 minutes for negative interactions compared with 10.77 minutes for non-negative interactions, while mean durations were 9.82 and 10.68 minutes, respectively, and both had same median (3.27 minutes).

\subsubsection{Acoustic Context Validation}

Across the study, participants provided 2,591 context-validation annotations spanning 99 distinct context labels: 1,782 were rated correct, 753 incorrect, and 56 maybe. After excluding "maybe" responses, 70.30\% (1,782/2,535) of determinate annotations were rated correct.

We next examined participant-rated accuracy for the 10 contexts most frequently predicted during social interactions. Speech was by far the most frequently predicted context, as expected given that this analysis was restricted to social interactions. Participant-rated accuracy varied substantially across contexts. Five of the 10 contexts achieved accuracy above 75\%: Inside, small room (92.15\%), Speech (88.91\%), Silence (88.49\%), Music (78.57\%), and Outside, rural or natural (75.86\%). Except for Boat, Water vehicle and Outside, rural or natural, each with 29 determinate annotations, all of the top-10 contexts had at least 50 annotations; Speech, Inside, small room, Vehicle, and Silence each had more than 300.

\begin{figure}
\centering
\includegraphics[width=1\linewidth]{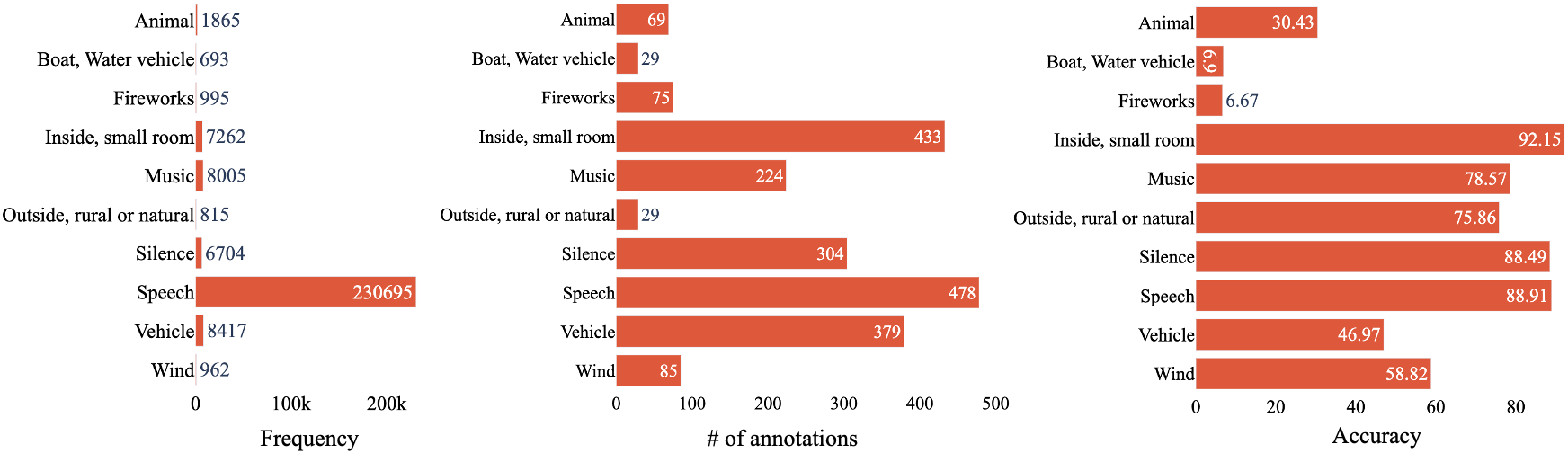}
\caption{Prevalence and participant-rated correctness of the 10 most frequently predicted acoustic contexts. (a) Frequency of YAMNet predictions for each context, (b) number of participant annotations available for each context, and (c) percentage of determinate annotations rated as correct. Contexts are ordered alphabetically.}
\label{raw_context_predict_YAMNet}
\end{figure}

For rule mining, we retained contexts with a correctness rate greater than 50\% and selected the four most frequently occurring contexts (Speech, Silence, Music, Inside small room) among those meeting this criterion. As shown in Figure \ref{raw_context_predict_YAMNet} (a), the remaining eligible contexts occurred substantially less frequently. Including these sparse contexts could result in variables dominated by context absence and, consequently, association rules driven primarily by non-occurrence. We therefore restricted the context-prevalence features to these four contexts for the rule-mining analysis only. For each sensing window, we calculated the percentage of within-window YAMNet predictions assigned to each selected context and used these percentages as contextual behavioral markers in the rule mining analysis.

\begin{table}[!htbp]
\centering
\begin{tabular}{lccccc}
\toprule
\textbf{Antecedents} & \textbf{Interact} & \textbf{Win.} & \textbf{Sup.} & \textbf{Con.} & \textbf{Lift}\\
    \midrule
    Music=absent \& flatness\_std=high \& level\_mean=low & Negative & 139 & 0.02 & 0.11 & 2.22 \\
    flatness\_std=high \& level\_mean=low & Negative & 148 & 0.02 & 0.10 & 2.10 \\
    Music=absent \& flatness\_std=high & Negative & 213 & 0.02 & 0.08 & 1.75 \\
    flatness\_std=high \& onset\_strength\_mean=high & Negative & 104 & 0.01 & 0.08 & 1.75 \\
    flatness\_std=high & Negative & 226 & 0.03 & 0.08 & 1.64 \\
    Music=absent \& level\_mean=low & Negative & 193 & 0.02 & 0.08 & 1.63 \\
    Speech=low \& level\_mean=low & Negative & 101 & 0.01 & 0.08 & 1.61 \\
    level\_mean=low & Negative & 213 & 0.02 & 0.07 & 1.55 \\
    Music=absent \& onset\_strength\_mean=high & Negative & 162 & 0.02 & 0.07 & 1.36 \\
    Music=absent \& Speech=low & Negative & 123 & 0.01 & 0.07 & 1.36 \\
    
    \midrule
    \midrule
    
    Inside, small room=absent \& level\_mean=high \& level\_std=high & Non-Neg & 1198 & 0.14 & 0.99 & 1.04 \\
    Music=absent \& level\_mean=high \& level\_std=high & Non-Neg & 897 & 0.10 & 0.99 & 1.04 \\
    level\_mean=high \& level\_std=high & Non-Neg & 1239 & 0.14 & 0.99 & 1.04 \\
    Inside, small room=absent \& flatness\_std=mid \& level\_mean=high & Non-Neg & 1067 & 0.12 & 0.99 & 1.04 \\
    flatness\_std=mid \& level\_mean=high & Non-Neg & 1108 & 0.13 & 0.99 & 1.04 \\
    Inside, small room=absent \& flatness\_std=mid \& level\_std=high & Non-Neg & 1032 & 0.12 & 0.99 & 1.04 \\
    flatness\_std=mid \& level\_std=high & Non-Neg & 1132 & 0.13 & 0.99 & 1.04 \\
    Inside, small room=absent \& flatness\_std=mid \& onset\_strength\_mean=low & Non-Neg & 1003 & 0.12 & 0.98 & 1.03 \\
    Speech=high \& level\_mean=high & Non-Neg & 1202 & 0.14 & 0.98 & 1.03 \\
    Inside, small room=absent \& level\_mean=high \& onset\_strength\_mean=low & Non-Neg & 1290 & 0.15 & 0.98 & 1.03 \\
    \bottomrule
\end{tabular}
\caption{Top 10 within-window rules for each interaction type ranked by lift, each with a support count of at least 100 windows. Non-Neg., Sup., Con., and Win. denote the non-negative interaction class, support, confidence, and number of windows (support count), respectively. In the antecedents, std and mid denote standard deviation and medium, respectively.}
\label{within_win_rule}
\end{table}

\subsubsection{Within-Window Acoustic and Contextual Patterns}

Association-rule mining identified combinations of within-window acoustic and contextual characteristics associated with negative and non-negative interactions. For example, \textit{level\_mean=low}, retained at the 200-window threshold, had a confidence of 0.07 and lift of 1.55 (Supplementary Table 4). At 150 windows, the more specific rule \textit{Music=absent \& level\_mean=low} was retained (confidence = 0.08, lift = 1.63) (Supplementary Table 3). At 100 windows, \textit{Music=absent \& flatness\_std=high \& level\_mean=low} was additionally retained and exhibited higher confidence and lift (confidence = 0.11, lift = 2.22; Table~\ref{within_win_rule}). We therefore used 100 windows as the minimum support count for negative-interaction rules. For interpretability, we report the 10 rules with the highest lift for each interaction class; non-negative-interaction rules were separately required to have support of at least 0.10.

Negative-interaction rules repeatedly included high variability in spectral flatness together with low mean audio level (Table~\ref{within_win_rule}). Spectral flatness characterizes whether an acoustic signal is more tone-like or noise-like; high variability therefore reflects greater fluctuation between these acoustic characteristics within a window. Windows characterized by both high spectral-flatness variability and low mean audio level had a negative-interaction rate 2.10 times the overall baseline rate (confidence = 0.10, lift = 2.10). When the absence of Music was added to these two characteristics, lift increased to 2.22. In contrast, non-negative-interaction rules included medium spectral-flatness variability together with high mean audio level, indicating a contrasting pattern of lower acoustic variability and higher average sound levels.

Spectral-flatness variability and mean audio level recurred throughout the highest-lift rules. Among the top 10 negative-interaction rules, spectral-flatness standard deviation appeared in five and mean audio level appeared in five, with at least one of these characteristics present in eight. Among the top 10 non-negative-interaction rules, spectral-flatness standard deviation appeared in five and high mean audio level appeared in seven; at least one of these characteristics appeared in all 10 rules. Thus, spectral-flatness variability and audio level consistently contributed to the acoustic patterns differentiating negative- and non-negative-interaction windows.

Onset strength provided an additional contrast. Onset strength captures abrupt changes in the acoustic signal, with higher mean onset strength indicating stronger or more frequent acoustic changes within a window. High mean onset strength appeared in negative-interaction rules, including a rule combining high onset strength with high spectral-flatness variability (lift = 1.75). In contrast, low onset strength appeared among non-negative-interaction rules (Table~\ref{within_win_rule}). Overall, the rule-mining results indicate that negative-interaction windows were associated with combinations reflecting greater within-window acoustic variability and lower average sound levels, whereas non-negative-interaction windows were associated with comparatively lower variability and higher sound levels.

Across the highest-lift rules, spectral-flatness variability and mean audio level emerged as the most consistent differentiating features. Negative-interaction windows were characterized primarily by lower mean audio levels and greater acoustic variability, whereas non-negative-interaction windows were more consistently characterized by higher mean audio levels and lower or moderate variability.

\begin{table}[!htbp]
\centering
\begin{tabular}{lccccc}
\toprule
\textbf{Antecedents} & \textbf{Interaction} & \textbf{\# of Int.} & \textbf{Support} & \textbf{Con.} & \textbf{Lift}\\
    \midrule
    Speech=high \& level\_mean=high & Negative & 16 & 0.02 & 0.13 & 2.24 \\
    Speech=high \& flatness\_mean=high & Negative & 16 & 0.02 & 0.11 & 1.97 \\
    flatness\_mean=high \& level\_mean=high & Negative & 16 & 0.02 & 0.10 & 1.67 \\
    Inside, small room=high & Negative & 20 & 0.02 & 0.09 & 1.64 \\
    context\_volatility=high & Negative & 24 & 0.03 & 0.08 & 1.39 \\
    Speech=high & Negative & 23 & 0.03 & 0.08 & 1.36 \\
    Music=no $\Delta$ & Negative & 30 & 0.03 & 0.08 & 1.34 \\
    level\_mean=high & Negative & 23 & 0.03 & 0.08 & 1.33 \\
    Silence=no $\Delta$ \& onset\_strength\_mean=high & Negative & 15 & 0.02 & 0.07 & 1.29 \\
    flatness\_mean=high & Negative & 21 & 0.02 & 0.07 & 1.21 \\
    
    \midrule
    \midrule

    context\_volatility=mid \& level\_mean=mid & Non-neg & 110 & 0.12 & 0.99 & 1.05 \\
    Silence=low & Non-neg & 106 & 0.12 & 0.98 & 1.04 \\
    level\_mean=mid \& onset\_strength\_mean=low & Non-neg & 94 & 0.10 & 0.98 & 1.04 \\
    Inside, small room=no $\Delta$ \& onset\_strength\_mean=low & Non-neg & 112 & 0.12 & 0.97 & 1.03 \\
    Silence=no $\Delta$ \& level\_mean=mid & Non-neg & 186 & 0.21 & 0.97 & 1.03 \\
    Silence=no $\Delta$ \& flatness\_mean=mid & Non-neg & 176 & 0.20 & 0.97 & 1.03 \\
    Music=high \& Silence=no $\Delta$ & Non-neg & 137 & 0.15 & 0.97 & 1.03 \\
    Speech=low \& level\_mean=mid & Non-neg & 102 & 0.11 & 0.97 & 1.03 \\
    Music=high & Non-neg & 166 & 0.18 & 0.97 & 1.03 \\
    flatness\_mean=low \& level\_mean=mid & Non-neg & 94 & 0.10 & 0.97 & 1.03 \\
    \bottomrule
\end{tabular}
\caption{Results showing rules on temporal variation in acoustic characteristics. The top 10 rules for each interaction type are ranked by lift, with each rule having a support count of at least 15 interactions. Here, high, mid, and low represent high, medium, and low change, respectively, between consecutive windows within an interaction. No $\Delta$ represents no change. Here, \# of Int. and Con. denote the number of interactions (support count) and confidence, respectively.}
\label{bet_win_rule}
\end{table}

\subsubsection{Temporal Variation Across Interaction Windows}

Because temporal changes could be calculated only for interactions containing at least two sensing windows, this analysis included 901 interactions: 52 negative and 849 non-negative. Similar to the within-window analysis, we conducted a sensitivity analysis using minimum support-count thresholds of 10, 15, and 20 negative interactions. A threshold of 10 allowed rules supported by as few as 10 of the 52 negative interactions (19.23\%) and retained several highly specific patterns based on relatively few interactions (Supplementary Table~5). In contrast, a threshold of 20 required each rule to occur in at least 38.46\% of negative interactions and retained only six negative-interaction rules, all containing a single antecedent condition, without yielding higher confidence or lift (Supplementary Table~6). We therefore selected a threshold of 15, requiring each reported rule to occur in at least 15 negative interactions (28.85\%) while retaining four multifeature rules; confidence and lift among the reported rules reached 0.13 and 2.24, respectively (Table~\ref{bet_win_rule}). We report the 10 rules with the highest lift for each interaction class; non-negative-interaction rules were separately required to have support of at least 0.10.

 Large changes in both spectral flatness and speech proportion were associated with negative interactions (Table~\ref{bet_win_rule}). Spectral-flatness change appeared in three negative-interaction rules and was categorized as high in all three. In contrast, non-negative-interaction rules consistently involved low or moderate changes in spectral flatness. For example, the combination of low spectral-flatness change and moderate volume change was associated with non-negative interactions.

The temporal results also complemented the within-window findings. Within individual windows, higher speech proportion and higher audio level were associated with non-negative interactions, whereas lower speech proportion and lower audio level were associated with negative interactions. Across consecutive windows, non-negative interactions were associated with small changes in speech proportion and moderate changes in audio level. Negative interactions, in contrast, exhibited larger changes in speech proportion. Thus, negative interactions were characterized not only by less speech within individual windows, but also by greater fluctuation in speech presence across the course of the interaction.

This pattern extended beyond speech. Among the highest-lift negative-interaction rules, high temporal change appeared across multiple acoustic and contextual characteristics, including speech proportion, audio level, spectral flatness, onset strength, the small-room context, and overall context volatility (Table~\ref{bet_win_rule}). In contrast, non-negative-interaction rules generally involved low or moderate changes in speech proportion, audio level, onset strength, spectral flatness, and context volatility. Music was an exception, with high temporal change appearing in two overlapping non-negative-interaction rules. Overall, these patterns indicate that negative interactions were associated with greater temporal variation across multiple acoustic and contextual dimensions, whereas non-negative interactions were characterized by comparatively more stable patterns across sensing windows.

Notably, the within-window and temporal analyses revealed different patterns for speech. Whereas negative-interaction windows were associated with lower speech prevalence within individual sensing windows, negative interactions were also associated with greater changes in speech prevalence across consecutive windows.

\subsection{RQ2: Existing Audio and Emotion Models as Proxies for Interaction Quality}

\subsubsection{General-Purpose Audio Model as a Proxy for Interaction Quality}
\label{general_purpose_model}

\begin{figure}[!htbp]
    \centering
    \includegraphics[width=0.75\linewidth]{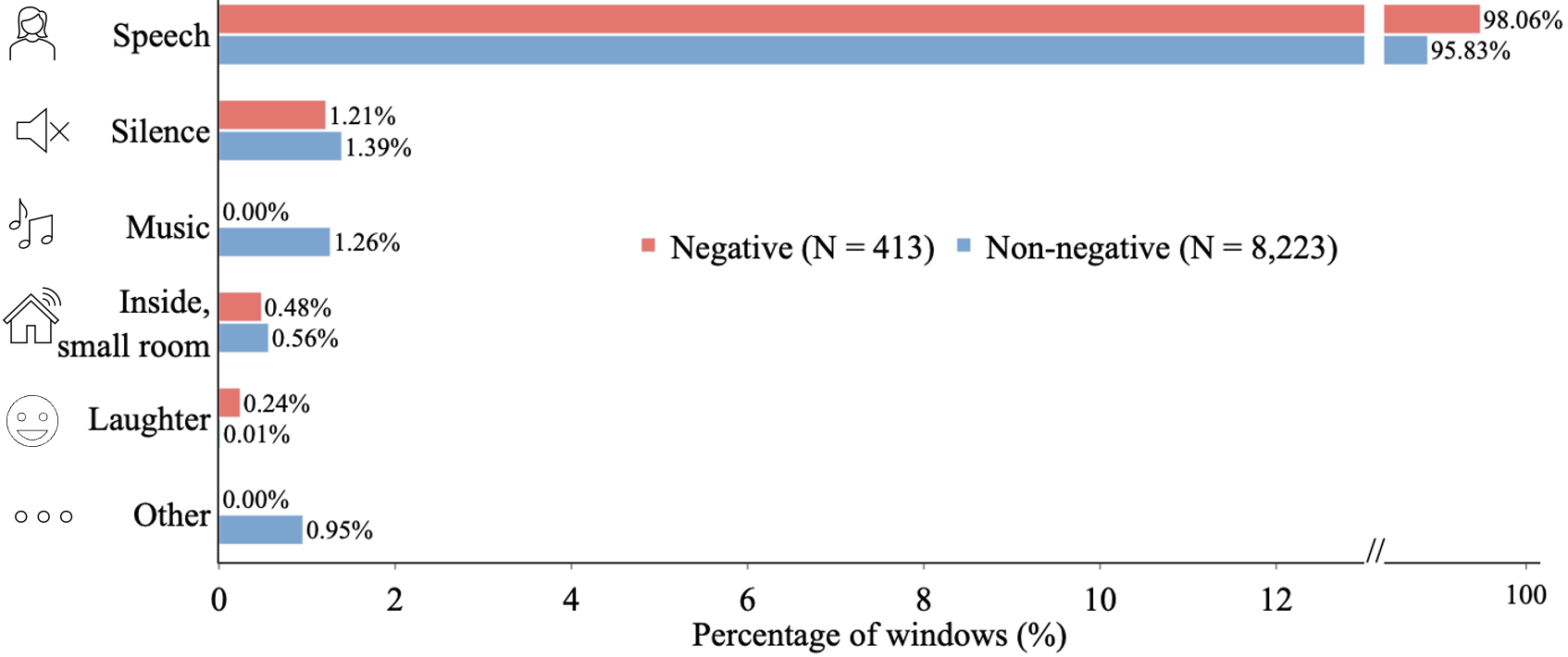}
    \caption{Distribution of YAMNet-predicted classes across negative and non-negative interaction windows. The x-axis shows the percentage of windows in each interaction category for which each class had the highest mean YAMNet score. The analysis included 413 negative-interaction windows and 8,223 non-negative-interaction windows.}
    \label{Per_Win_YAMNet_Class}
\end{figure}

To examine whether YAMNet's acoustic-context predictions differentiated negative and non-negative interaction windows, we averaged each of YAMNet's 521 class scores across all patches within each window and assigned the class with the highest mean score. Among the 413 eligible negative-interaction windows, Speech was assigned to 405 (98.06\%), Silence to five (1.21\%), Inside, small room to two (0.48\%), and Laughter to one (0.24\%) (Figure~\ref{Per_Win_YAMNet_Class}).

A similar pattern emerged for non-negative interactions. Among the 8,223 eligible non-negative-interaction windows, YAMNet assigned 20 distinct classes. Speech dominated, occurring in 7,880 windows (95.83\%), followed by Silence in 114 (1.39\%), Music in 104 (1.26\%), and Inside, small room in 46 (0.56\%) (Figure~\ref{Per_Win_YAMNet_Class}). Together, these four classes accounted for 8,144 non-negative-interaction windows (99.04\%).

The dominant YAMNet classes were among those with relatively high participant-rated accuracy in the study-wide context validation. Speech, Silence, Music, and Inside, small room had participant-rated accuracies ranging from 78.57\% to 92.15\%, with Speech achieving 88.91\% accuracy (Figure~\ref{raw_context_predict_YAMNet}). Despite this accuracy, the window-level predictions provided little differentiation between interaction classes: Speech was the dominant prediction for more than 95\% of both negative and non-negative windows. Thus, YAMNet could frequently identify the broad acoustic context while providing limited information about whether an interaction was experienced as negative or non-negative. This is not surprising. YAMNet’s classes describe kinds of sound, not how a conversation is going, so it has no class that could carry the information we want. We include the result because reusing such a model is a common first step, and the result shows plainly why that step is not enough.

\subsubsection{Speech Emotion Recognition Model}
\label{sec:emotion-rec-model}

\begin{figure}[!htbp]
    \centering
    \includegraphics[width=0.75\linewidth]{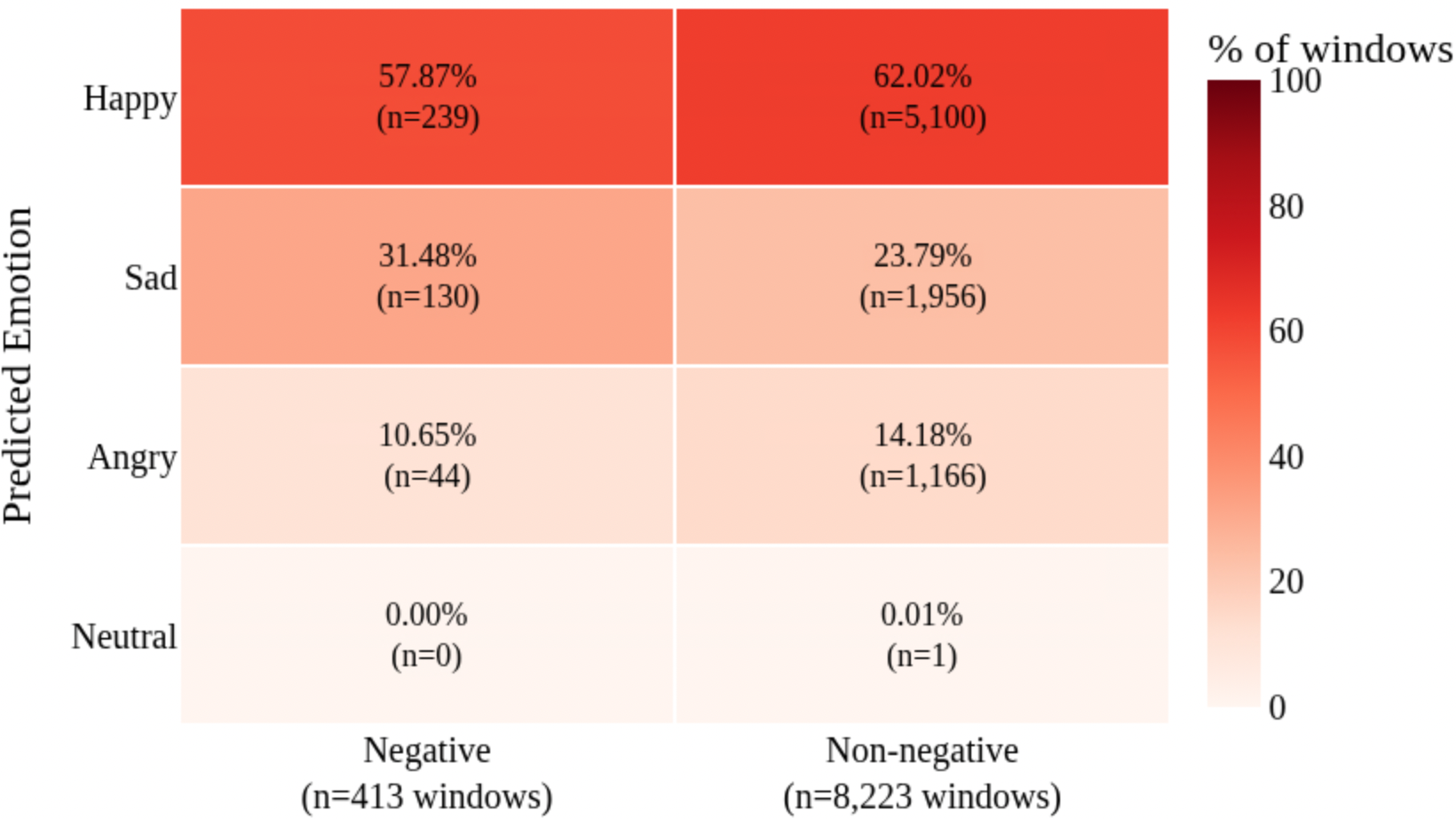}
    \caption{Distribution of speech-emotion model predictions across negative and non-negative interaction windows. Cell colors represent the percentage of windows within each interaction category assigned to each predicted emotion; annotations show the corresponding percentages and window counts.}
    \label{fig:emotion_model_predict}
\end{figure}

The speech emotion recognition model produced broadly similar emotion distributions across negative and non-negative interaction windows, with Happy as the dominant predicted emotion in both classes (Figure~\ref{fig:emotion_model_predict}). Among negative-interaction windows, 57.87\% were classified as Happy ($n=239$), 31.48\% as Sad ($n=130$), and 10.65\% as Angry ($n=44$). Among non-negative-interaction windows, 62.02\% were classified as Happy ($n=5,100$), 23.79\% as Sad ($n=1,956$), and 14.18\% as Angry ($n=1,166$). Neutral predictions were essentially absent in both classes.

The largest difference between interaction classes was observed for Sad, which was 7.69 percentage points more frequent among negative-interaction windows. Happy predictions were 4.15 percentage points less frequent among negative windows, while Angry predictions were also 3.53 percentage points less frequent. Thus, participant-reported negative interaction experience was associated with a modest shift toward predicted sadness, but did not correspond to a broader shift toward negatively valenced emotion categories. Overall, the model's categorical emotion outputs provided limited differentiation between negative and non-negative interaction experiences.

\subsection{RQ3: Detecting Negative Interaction Experiences with QualSense}

\subsubsection{Classification Performance and Temporal Sensitivity}
\label{sec:classificationperf}
\begin{figure}[!htbp]
    \centering
    \includegraphics[width=1\linewidth]{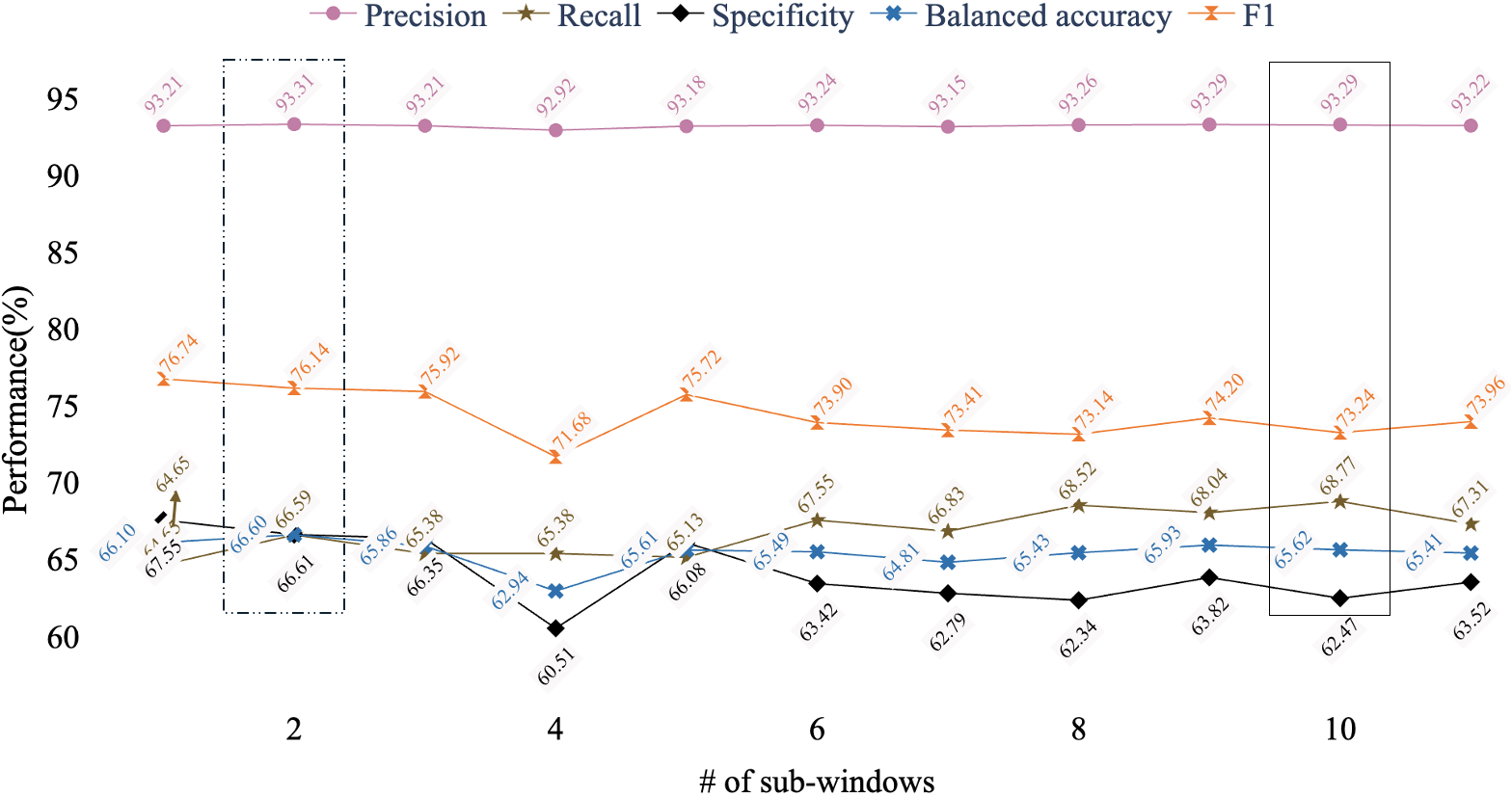}
    \caption{Model performance across different numbers of temporal sub-windows for  classifying windows from negative versus non-negative interactions.  The \colorbox{yellow!30}{dash-dotted box} highlights the two-sub-window configuration, which achieved the highest balanced accuracy, while the  \colorbox{green!20}{solid black box} highlights the ten-sub-window  configuration, which achieved the highest sensitivity.}
    \label{fig:perf_sub_win}
\end{figure}

We first trained QualSense using 11 temporal sub-windows, the setting suggested by YAMNet's timing (Section ~\ref{sec:rq3}) and it reached a balanced accuracy of 65.41\%. We then varied the number of sub-windows from one (which uses no temporal subdivision) to ten (Figure~\ref{fig:perf_sub_win}).

Two sub-windows gave the best balanced accuracy (66.60\%), with 66.59\% sensitivity, 66.61\% specificity, 93.31\% precision, and a 76.14\% F1 score. Every configuration using more than one sub-window achieved higher sensitivity than the one-sub-window configuration, which achieved 64.65\% sensitivity. Sensitivity was highest with 10 sub-windows (68.77\%), representing a 4.12-percentage-point improvement over the one-sub-window configuration. In plain terms, the model does somewhat better when it can see how the audio changes within the window, but the gain is a few percentage points rather than a step change.

\subsubsection{Comparison with Emotion-Based Baseline}
We additionally compared QualSense with the emotion-based baseline described in Section~\ref{sec:emotion_baseline}. Using the four speech-emotion probabilities to distinguish negative from non-negative interaction windows, the baseline achieved 48.67\% sensitivity, 67.51\% specificity, and 58.09\% balanced accuracy (Table~\ref{perf_ablation_by_module}). Compared with this baseline, the full QualSense model increased sensitivity by 17.92 percentage points and balanced accuracy by 8.51 percentage points, while achieving comparable specificity. These results indicate that directly modeling acoustic, contextual, and temporal information was substantially more effective at identifying windows from negative interactions than using the outputs of the reproduced speech-emotion model.

\subsubsection{Ablation Study}

To examine the contributions of the three input sources---log-mel representations, YAMNet-predicted context proportions, and YAMNet embeddings---we conducted an ablation study using the two-sub-window configuration, which achieved the highest balanced accuracy in the temporal sensitivity analysis (Table~\ref{perf_ablation_by_module}). For each ablation, the remaining model architecture and training settings were held constant. The full model, incorporating all three inputs, achieved 66.59\% sensitivity, 66.61\% specificity, and 66.60\% balanced accuracy.

When the predicted-context proportions were removed and only YAMNet embeddings were used to condition the log-mel representations, sensitivity, specificity, and balanced accuracy decreased to 63.68\%, 64.79\%, and 64.24\%, respectively. When YAMNet embeddings were removed and only the predicted-context proportions were used for conditioning, the model achieved 65.62\% sensitivity, 61.07\% specificity, and 63.35\% balanced accuracy. Compared with the embedding-only variant, the context-proportion-only variant achieved 1.94 percentage points higher sensitivity but 3.72 percentage points lower specificity, indicating a tradeoff between sensitivity to negative-interaction windows and specificity for non-negative-interaction windows.

Finally, removing both YAMNet-derived context proportions and embeddings produced the log-mel-only model, which achieved 64.65\% sensitivity, 60.84\% specificity, and 62.75\% balanced accuracy. Relative to the log-mel-only model, incorporating both YAMNet-derived inputs increased sensitivity by 1.94 percentage points, specificity by 5.77 percentage points, and balanced accuracy by 3.85 percentage points. The full model achieved the highest sensitivity, specificity, and balanced accuracy among the evaluated variants, indicating that incorporating both YAMNet-predicted context proportions and embeddings provided information beyond the log-mel representations alone.

\begin{table}[!htbp]
\centering
\begin{tabular}{lcccccc}
\toprule
Condition & N samples & Precision & Sensitivity & Specificity & BA & F1 \\
\midrule
Log\_mel & 8636 & 92.88 & 64.65 & 60.84 & 62.75 & 71.90 \\
Log\_mel\_\&\_context & 8636 & 92.97 & 65.62 & 61.07 & 63.35 & 72.11 \\
Log\_mel\_\&\_embeddings & 8636 & 93.01 & 63.68 & 64.79 & 64.24 & 74.76 \\
\textbf{Full model} & \textbf{8636} & \textbf{93.31} & \textbf{66.59} & \textbf{66.61} & \textbf{66.60} & \textbf{76.14} \\
\midrule
Emotion baseline \cite{Sharan_Mascolo_Schuller_2024} & 8636 & 92.05 & 48.67 & 67.51 & 58.09 & 76.17\\
\bottomrule
\end{tabular}
\caption{Performance of QualSense under different input configurations and comparison with the emotion-based baseline. The emotion-based baseline uses the Angry, Happy, Sad, and Neutral probabilities produced by the reproduced speech-emotion model as features for negative versus non-negative interaction classification. BA denotes balanced accuracy.}
\label{perf_ablation_by_module}
\end{table}

\section{Discussion}

\subsection{RQ1: What Characterizes a Negative Social Interaction?}

Our findings suggest that negative interactions are not defined by a single acoustic cue, but by combinations of cues that may together reflect lower or more unstable engagement. Negative-interaction rules frequently combined lower audio levels with greater acoustic variability, whereas non-negative interactions more often reflected higher audio levels and greater stability. SocialPulse previously showed that speech alone may not capture the range of behaviors occurring during real-world social interactions~\cite{SocialPulse_Detailed}; our findings extend this observation to interaction quality, suggesting that how multiple acoustic characteristics occur together may be more informative than any individual feature. This interpretation is consistent with broader literature showing that negative or stressful emotional states are better distinguished by combinations of acoustic features than by individual features alone~\cite{schewski_measuring_2025}.

The second pattern is that negative interactions were characterized by more variable acoustic cues over time. Negative interactions were associated not only with lower speech proportion within individual windows, but also with greater fluctuations in speech proportion, audio level, spectral flatness, onset strength, and acoustic context across windows. In contrast, non-negative interactions tended to exhibit relatively higher and more stable speech-related patterns. This suggests that interaction quality may be reflected not simply by what an interaction sounds like at a particular moment, but by how its acoustic characteristics evolve over time. However, these differences are small and rest on 52 negative interactions, so we offer \textit{temporal instability} as currently the most likely interpretation of the data, rather than as a settled finding.

Although our analysis does not directly test person-specific deviations from baseline, it is possible that negative interactions involve greater departures from an individual's typical patterns of  interaction (consistent with experience-sampling research showing that less typical everyday interactions are associated with lower self-reported connectedness and well-being~\cite{hall_typicality_2021}). More broadly, social interaction research emphasizes that social phenomena unfold dynamically across sequences and should be understood as temporal processes rather than isolated moments~\cite{lehmann-willenbrock_modeling_2018}. Related digital mental health research has similarly demonstrated the importance of longer-term temporal patterns in speech for understanding outcomes such as depressive symptoms~\cite{fushimi_beyond_2026}. Taken together, these findings suggest an important direction for future sensing systems: moving beyond detecting the presence of particular acoustic behaviors toward modeling how patterns of behavior change throughout an interaction and relative to an individual's typical social behavior.

\subsection{RQ2: Can Existing Audio and Emotion Models Capture How an Interaction Is Experienced?}

Our findings highlight an important distinction between recognizing \textit{what is acoustically occurring} during an interaction and understanding \textit{how that interaction is experienced}. The general-purpose audio model, YAMNet, predicted participants' acoustic context with an overall accuracy of 70.30\%, although performance varied substantially across contexts. Common contexts such as Small Room, Speech, and Silence were identified with relatively high accuracy (92.15\%, 88.91\%, and 88.49\%, respectively), whereas less common predictions such as Fireworks, Boat/Water Vehicle, and Animal were substantially less reliable. These findings suggest that existing general-purpose audio models can provide useful proxies for some aspects of the acoustic context surrounding naturalistic social interactions. However, recognizing an audible context does not necessarily reveal how an interaction is experienced. For example, Speech was predicted in more than 95\% of windows from both negative and non-negative interactions. Thus, even when Speech was correctly recognized, its presence provided little information for distinguishing interaction quality.

This audible context vs. interaction experience distinction was even more apparent when applying an existing emotion-recognition model. Audio windows belonging to participant-reported negative interactions were frequently assigned the \textit{happy} emotion class. One explanation is a domain mismatch: the emotion-recognition model was trained on actors portraying emotional speech collected under controlled conditions, which may not generalize to naturalistic smartwatch audio. However, apparent disagreement between predicted emotion and reported interaction quality should not necessarily be interpreted as model error. Participants evaluated interactions as a whole, whereas the emotion model operated on sampled audio windows. An interaction experienced as negative may not contain negative affect throughout the entire duration. Without window-level reports of experienced emotion, we cannot determine the extent to which these predictions reflect model error versus genuine affective variation within negative interactions.

\subsection{RQ3: Can Negative Interaction Experiences Be Detected from Smartwatch Audio?}

Identifying windows that belong to negative interactions was challenging for two reasons. First, the evaluation dataset was severely imbalanced, containing only 413 negative-interaction windows compared with 8,223 non-negative-interaction windows. Second, as shown in RQ2, existing general-purpose audio and emotion-recognition models did not provide valid proxies for distinguishing negative from non-negative interaction experiences. Despite these challenges, QualSense distinguished negative-interaction windows with 66.59\% sensitivity, 66.61\% specificity, and 66.60\% balanced accuracy. Although this performance leaves substantial room for improvement, it provides initial evidence that participant-reported interaction quality can be inferred from passively sensed acoustic information even when negative interactions are relatively rare. For future applications, an important consideration is how to balance potentially useful support against unnecessary or poorly timed notifications. The observed performance does not support acting on every prediction, but instead motivates careful consideration of when and how a system should engage the wearer. We discuss these tradeoffs in Section~\ref{sec:designimplications}.

The comparison with the emotion-based baseline further reinforces the distinction identified in RQ2 between expressed vocal emotion and subjective interaction experience. Although the continuous emotion probabilities contained some information about interaction quality, they achieved only 58.09\% balanced accuracy and substantially lower sensitivity than QualSense (48.67\% versus 66.59\%). Thus, the limited differentiation observed from categorical emotion predictions in RQ2 was not simply a consequence of reducing the model outputs to a single emotion label. Directly modeling acoustic, contextual, and temporal information provided substantially greater sensitivity to participant-reported negative interaction experience.

Two aspects of the model appear particularly important. First, every configuration containing more than one sub-window achieved higher sensitivity than the one-sub-window configuration, which represents no temporal subdivision. Sensitivity increased from 64.65\% with one sub-window to a maximum of 68.77\% with 10 sub-windows, an improvement of 4.12 percentage points. This pattern suggests that preserving temporal variation within the sensing window can improve sensitivity in negative interaction detection. Importantly, this result converges with our RQ1 findings: rule mining similarly identified greater variation in acoustic behavioral markers as characteristic of negative interactions. Together, these findings suggest that temporal dynamics may carry information about interaction quality that is lost when acoustic information is aggregated across the entire window.

Second, incorporating YAMNet-predicted acoustic contexts and embeddings increased balanced accuracy from 62.75\% for the log-mel-only model to 66.60\% for the full context-aware model. This finding is particularly interesting in light of RQ2: although general-purpose audio predictions were insufficient as direct proxies for whether an interaction was experienced as negative, the representations produced by such models still provided useful contextual information when incorporated into a model trained specifically to predict participant-reported interaction quality. This result is also consistent with prior work showing that perceived social-interaction quality depends on contextual factors such as physical location~\cite{fernandez2025quality}. Thus, general-purpose audio models may be more useful as sources of contextual representation than as direct measures of subjective interaction experience.

Collectively, the temporal and context-aware results suggest that detecting negative interaction experiences requires moving beyond static acoustic cues. QualSense benefits both from modeling how acoustic behavior changes over time and from representing the broader acoustic context in which those behaviors occur. These findings provide a promising foundation for future systems that incorporate longer temporal histories, multimodal behavioral and physiological signals, and person-specific patterns to better identify interactions that may warrant support.

\subsection{Toward Experience-Aware Social Sensing}

QualSense points toward a broader direction for social sensing: moving beyond detecting observable social behavior toward modeling how social interactions are subjectively experienced, which we refer to as \textit{experience-aware social sensing}. This framing opens new opportunities for how social-sensing systems might be designed and used, while also introducing important questions about when such inferences should lead to action, how they can be implemented on everyday devices, and how subjective social experience can be sensed responsibly.

\subsubsection{From Detection to Support}

Detecting a negative interaction is not an end in itself. Its value is as context for offering support close to the moment, as Figure~\ref{fig:teaser} imagines. But the accuracy we observed means such support cannot be triggered by a single flagged window without annoying the wearer most of the time. Section~\ref{sec:designimplications} sets out what a system could do instead.

This interaction negativity detection may be particularly relevant for interventions targeting difficulties tied to social experiences. In social anxiety, for example, negative social encounters can contribute to avoidance, negative interpretations, and post-event processing \cite{american_psychiatric_association_diagnostic_2022, chen_interpretation_2020, flynn_post-event_2025}. Experience-aware sensing could eventually provide a mechanism for offering support close in time to these moments, rather than relying solely on interventions delivered at predetermined times or in response to self-report. 

However, detecting a potentially negative interaction does not establish that an intervention is needed or beneficial. Future work should evaluate whether these inferred moments correspond to periods of intervention receptivity, what forms of support are appropriate, and whether incorporating sensed interaction experience improves outcomes relative to interventions delivered without this contextual information.

\subsubsection{On-Device Deployment}

QualSense was designed with real-time, on-watch deployment in mind. It was developed using the same TensorFlow and Keras ecosystem as SocialPulse, providing a path toward conversion to TensorFlow Lite for on-watch inference. SocialPulse provides an important implementation precedent: its complete sensing pipeline, including YAMNet, was executed on Samsung Galaxy Watches and operated for approximately 10 hours under its configured duty cycle. Thus, although we did not deploy QualSense on-watch in the present study, the underlying sensing and modeling components have previously been demonstrated on smartwatch hardware.

Our ablation results also reveal an important tradeoff between predictive performance and computational complexity. The log-mel-only model contained just 3,161 parameters, an 84.62\% reduction from the 20,553 parameters in the full downstream QualSense model, while achieving 62.75\% balanced accuracy compared with 66.60\% for the full model. The full inference pipeline additionally requires YAMNet, which contains approximately 3.7 million parameters and supplies both predicted acoustic contexts and embeddings. In contrast, although our log-mel representations were extracted using YAMNet's feature-extraction implementation, their computation consists of fixed signal-processing operations that can be implemented independently of YAMNet's learned classification network.\footnote{Implementation details are available at \url{https://github.com/tensorflow/models/blob/master/research/audioset/yamnet/features.py}.} The log-mel-only pipeline therefore would not require YAMNet's learned weights, substantially reducing its computational footprint.

These results suggest two potential deployment configurations. A lightweight log-mel-only implementation may be attractive when computational resources, battery life, or device form factor are primary constraints, including deployment on smartwatches or potentially smaller microphone-equipped devices such as earbuds. When greater predictive performance is prioritized, the context-aware model provides higher balanced accuracy at additional computational cost. 

More broadly, because QualSense relies primarily on acoustic sensing rather than specialized sensing hardware, the modeling approach has the potential to extend beyond the Samsung Galaxy Watch platform used in SocialPulse. Compatible Wear OS devices represent a natural next step, while adaptation to other microphone-equipped wearable platforms may also be possible where operating-system policies and access to acoustic sensing permit. This portability could ultimately enable interaction-quality sensing across a broader range of everyday wearable devices.

\subsubsection{Privacy and Ethical Considerations}

Audio sensing inherently raises privacy concerns because recordings may capture speech content and information about both the wearer and nearby individuals. QualSense limits this exposure through data minimization: it analyzes only 15--16 seconds of audio at a time (see Section~\ref{acoustic_char_method}) rather than continuously recording an interaction. Short, intermittent audio sampling has been used as a privacy-conscious approach to naturalistic behavioral sensing~\cite{Mehl_2017}. QualSense also requires shorter audio samples than prior systems developed for social-interaction detection~\cite{SocialBit_Dhand_Dahima_etal_2026, Liang2023-gi}, thereby reducing the amount of potentially sensitive audio that must be processed for each prediction. In addition, QualSense operates on log-mel spectrograms, a widely used representation for acoustic analysis~\cite{ai_sound_ana_system_review_JMIR_Park_Ji_25}, rather than directly modeling raw audio waveforms. Transforming audio into a time-frequency representation makes conversational content less directly accessible than retaining or analyzing the original waveform. 

\subsection{Design Implications}
\label{sec:designimplications}
Our small effects suggest some guidelines for designing systems to detect difficult social moments:

\begin{enumerate}
   \item \textbf{Do not act on a single flagged window.} Because negative windows are rare, most windows the model flags are not negative. A system that interrupted the wearer on every flag would be wrong far more often than right. Thus, in most cases, a system should combine evidence across an interaction, wait for several flagged windows before doing anything, and hold the inference until a natural pause rather than delivering it mid-conversation. 

\item \textbf{Ask the wearer and learn from the answer.} Expressed emotion and felt experience do not line up reliably (Section \ref{sec:emotion-rec-model}) and people differ in how they express a negative interaction (Section \ref{characterize_int}). A short question after a suspected interaction, such as \textit{"How did that go?"} does two things at once. It corrects the system and keeps the wearer, rather than the model, as the judge of how the interaction went. SocialPulse already showed that people will answer such prompts in daily life, so this is not a large ask.

\item \textbf{Watch for change, not for a sound.} Negative interactions were not marked by any single acoustic cue but by combinations of cues and by instability over time (Section \ref{characterize_int}). A system should therefore track how a person's interactions drift from their own usual pattern rather than matching a fixed acoustic signature. This calls for a personal baseline, built over the first days of use.

\item \textbf{Expect most days to hold nothing to find.} Half of our participants reported no negative interaction in three days. A system built for these moments will spend nearly all of its time detecting no negative interactions, so it should be quiet by default and its cost to the wearer when it is wrong should be minimal. Of course, this guidance is context-dependent; applying the system in a high conflict setting (e.g., an unhappy marriage with high levels of hostility) would require a tailored approach. 

\item \textbf{Do not use an off-the-shelf emotion model as the judge.} A model trained on actor-portrayed emotional speech labeled most windows from negative interactions as happy (Section \ref{sec:emotion-rec-model}). Reusing such a model as the arbiter of how an interaction went would produce a system that is confidently wrong. The representations these models learn can still help as input to a model trained on the person's own ratings, which is how we used YAMNet, but their output labels should not be trusted on their own.

\item \textbf{Sample rather than record and say so.} QualSense works from 15 seconds of audio every minute and a half and never keeps the waveform. Nonetheless, the log-mel representation can be inverted to speech and the other people in the conversation never agreed to be sensed. A deployed system should tell the wearer in plain language what is sampled, how long it is kept and what is inferred from it, and should give the wearer a simple way to pause sensing when they are with someone who would object.

\end{enumerate}
\section{Limitations}

This work has several limitations. First, acoustic data were collected for only 15 seconds every 1.5 minutes. Although this intermittent sensing strategy reduces the privacy risks associated with continuous audio collection, it provides only partial coverage of each interaction and may miss important acoustic events or changes occurring between sensing windows. Second, although SocialPulse collected more than 900 hours of naturalistic data from 38 participants across 120 participant study days, the dataset contained only 69 participant-reported negative interactions, contributed by 19 participants. Third, although we know which interactions participants experienced as negative, we do not know why they were perceived negatively. A negative rating could reflect conflict, exclusion, embarrassment, or other experiences that may have distinct acoustic and temporal characteristics. Fourth, the generalizability of these findings across populations (e.g., different cultures and clinical groups) and contexts also remains unknown. Accordingly, our results should be viewed as an initial characterization of negative social interactions in everyday life and validated in larger and more diverse samples.

The present analysis also focused on acoustic information and did not incorporate other behavioral and physiological signals available from wearable devices. This matters because prior work has shown that individuals with social anxiety exhibit distinct movement patterns before and after phone calls~\cite{gong2019understanding}, suggesting that behavioral changes surrounding an interaction may provide information beyond what is captured in the interaction's acoustic signal. 

\section{Conclusion}

This work shows that how an individual experiences a social interaction is not readily captured by a single acoustic cue or by existing models designed to recognize acoustic context or expressed emotion. Instead, negative interaction experiences are associated with combinations of acoustic characteristics and their temporal dynamics. We show that these patterns can be leveraged to identify windows belonging to participant-reported negative interactions from intermittently sampled smartwatch audio, and that incorporating temporal variation and acoustic context improves detection. Importantly, our findings highlight a distinction between recognizing what is happening acoustically and understanding how an interaction is experienced by the individual. QualSense provides a foundation for a new generation of wearable systems that can recognize potentially difficult social experiences and, ultimately, deliver support that is sensitive to when, where, and how individuals experience their everyday social interactions.

\section{Data and Code Availability}
\label{sec:datarelease}

To support reproducibility, we provide the processed dataset, preprocessing and analysis code, and trained QualSense models in an anonymous repository accompanying this submission. The processed dataset includes the privacy-preserving acoustic representations and associated interaction annotations used in the analyses; raw audio is not available because it was not retained during data collection. The repository also includes code for preprocessing, feature extraction, statistical analyses, model training and evaluation, and the trained model weights.

The dataset and models are available at \url{https://zenodo.org/records/22654440} and the source code is available at \url{https://zenodo.org/records/22687533}.

\section*{Disclosure of AI Use}
We used large language models (GPT, Claude, and Gemini) to assist with developing and revising source code and manuscript text, as well as creating Figure 1. All analyses, methodological decisions, and scientific claims were independently verified and approved by the authors, who take full responsibility for the final content.

\bibliographystyle{ACM-Reference-Format}
\bibliography{_ref}
\end{document}